\documentclass{aa}  
\usepackage{comment}
\usepackage{graphicx}
\usepackage[varg]{txfonts}
\usepackage{lipsum}
\usepackage{subcaption}         
\usepackage{lscape}             
\usepackage{placeins}           
                                
\usepackage[]{hyperref}
\usepackage{fancyvrb}
\usepackage{xcolor}

\def\gmag{\ensuremath{G}\xspace}
\def\gbp{\ensuremath{G_{\rm BP}}\xspace}
\def\grp{\ensuremath{G_{\rm RP}}\xspace}

\def\topcat{TOPCAT\xspace}

\begin{document}

   \title{\textit{Gaia} Data Release 4} 
   
   \subtitle{Characterising the variability of young stellar objects 
   } 

   \author{
   M. Audard\inst{1,\corrauth{Marc.Audard@unige.ch}}
          \and  M. Madarász\inst{2,3,4}
          \and J. Roquette\inst{1,5}
          \and  M. Szilágyi\inst{2,3}
          \and  G. Marton\inst{2,3}
          \and  T. Juhász\inst{2,3}
          \and  P. Ábrahám\inst{2,3,6}
          \and  A. Kóspál\inst{2,3}
     \and C.\ Chaudet\inst{7}
\and N.\ Chornay\inst{7}
\and B.\ Holl\inst{1}
\and G.\ Jevardat de Fombelle\inst{7}
\and N.\ Mowlavi\inst{1}
\and K.\ Nienartowicz\inst{7,8}
\and L.\ Rimoldini\inst{7}
\and P.\ Garc\'ia-Lario\inst{9}
\and P.\ Gavras\inst{10}
\and D.\ W.\ Evans\inst{11}
\and M.\ Riello\inst{11}
\and L.\ Eyer\inst{1}
     }
    \institute{Department of Astronomy, University of Geneva, Chemin Pegasi 51, 1290 Versoix, Switzerland
               \and
            Konkoly Observatory, Research Centre for Astronomy and Earth Sciences, Hungarian Research Network (HUN-REN), Konkoly-Thege Mikl\'{o}s \'{u}t 15-17, 1121 Budapest, Hungary
            \and
            CSFK, MTA Centre of Excellence, Budapest, Konkoly-Thege Miklós út 15-17., H-1121, Hungary   
            \and 
             Department of Experimental Physics, Institute of Physics, University of Szeged, D{\'o}m t{\'e}r 9, 6720 Szeged, Hungary
\and
Department of Basic Neurosciences, University of Geneva, Rue Michel Servet 1, 1206 Geneva, Switzerland
\and
Institute for Astronomy, University of Vienna,T\"urkenschanzstrasse 17, A-1180 Vienna
\and
Department of Astronomy, University of Geneva,
Chemin d'Ecogia 16, 1290 Versoix, Switzerland
\and
Sednai S\`arl,
Rue des Marbriers 4, 1204 Geneva, Switzerland
\and
European Space Agency (ESA),
European Space Astronomy Centre (ESAC),
Camino bajo del Castillo, s/n,
Urbanizaci\'on Villafranca del Castillo,
E-28692 Villanueva de la Ca\~nada, Madrid, Spain
\label{inst:esac}
\and
Starion for European Space Agency (ESA),
Camino bajo del Castillo, s/n,
Urbanizaci\'on Villafranca del Castillo,
Villanueva de la Ca\~nada, E-28692 Madrid, Spain
\label{inst:starion}
\and
Institute of Astronomy, University of Cambridge,
Madingley Road, Cambridge CB3 0HA, United Kingdom
            } 

   \date{}

 
    \abstract
   {The \textit{Gaia} Data Release 4 includes a variability analysis of young stellar objects (YSOs) to characterise their variability in the \gmag band and in the colour \gmag-\grp.
}
   {We describe the processing of the YSO sample selected using the classification module of the \textit{Gaia} DPAC variability pipeline. } 
   {The YSO pipeline was divided into two sub-modules. The first one uses the $G$-band time series to quantify its periodicity, asymmetry, timescale,  amplitude, and morphological class. The second one uses the \gmag and \grp time series to determine the evolution in the $G$ and $G-G_{\rm RP}$ plane, providing a sub-classification.}
   {A total of 218,341 sources have been published in the \texttt{vari\_yso} table after filtering down from the classified YSOs identified by the different supervised classifiers. The colour-magnitude diagram (CMD), along with the Galactic sky and distance distributions, shows that the sources are located in known star-forming regions, along the Galactic plane, and within 5~kpc. The morphological classes based on periodicity and asymmetry indices exhibit a variety of behaviours, with quasi-periodic sources dominating ($26.1\%$, while several other classes (from dippers to bursters) range from $11.1-19.4\%$, with small contributions from aperiod dippers ($8.4\%$), strictly periodic sources ($2.1\%$), or eclipsing binaries ($0.6\%$). Categories based on colour-magnitude slopes indicate a majority of sources ($52.9\%$) displaying intermediate behaviour (i.e. a mixture between fluctuating accretion, \texttt{FA}, and colour-independent, \texttt{CI}, variability), followed by many \texttt{FA} and \texttt{CI} sources  and a few short brightening (\texttt{SB}) sources. The estimated timescales (84\% sources) were determined by either a period search algorithm or a structure function; whereas for the remainder, an estimated timescale could not be determined. The peak-to-peak amplitudes in the \gmag band range from 0.02~mag up to 5 mag.}
   {\textit{Gaia} DR4 offers the community a new \gmag time-series processing of YSOs to characterise the classified YSOs candidates and identify typical variability timescales and amplitudes, along with thir subclasses.}


\titlerunning{\textit{Gaixa} DR4: Characterising the variability of YSOs}
\authorrunning{M. Audard et al.}

   \maketitle
\nolinenumbers

\section{Introduction}
Young stellar objects (YSOs) provide observational access to the earliest stages of stellar and planetary-system formation. An accurate census of these objects is essential to study the duration of the protostellar and pre-main-sequence phases, the dispersal of circumstellar material, and the processes that connect molecular clouds to young stars and, ultimately, to the main sequence. Such a census is difficult to construct because YSOs span a broad range of evolutionary states and may be deeply embedded, strongly extincted, unresolved, or confused with unrelated Galactic and extragalactic populations. Infrared excess, spectroscopic activity indicators, and spatial association with star-forming regions are therefore commonly combined with astrometric information to identify YSO candidates. The parallaxes and proper motions (and in many cases, radial velocities) provided by \textit{Gaia} have enabled the discovery and characterisation of young stellar populations over large areas of the sky, both through supervised classification and through kinematic membership analyses \citep[e.g.][]{Dzib2018,Zari2018,Kounkel2019,Kuhn2020,Roccatagliata2020,Prisinzano2022A&A...664A.175P, Kerr2023,hunt2021,Hunt2023,Hunt2024A&A...686A..42H}.

{Photometric variability provides an alternative way to the identification and characterisation of such objects. YSO variability is a defining property of many young stars \citep[e.g.][]{Joy1945,Herbst1994} and arises from several physical processes operating at different spatial and temporal scales, especially in the T Tau regime \citep{Cody_2014, Cody2018, Fischer2023}. Oscillations driven by the $\kappa$ mechanism (see e.g. \citealt{Marconi1998,Ripepi2011,Zwintz2014} and, the DR4 paper of \citealt{DR4-DPACP-276} and references therein), rotational modulation by spots (magnetic activity) can produce periodic or quasi-periodic changes \citep{Distefano2023,DR4-DPACP-305}, while variable accretion can generate stochastic variability, bursts, and longer-term changes in brightness \citep[e.g.][]{Fischer2023}. EXor- and FUor-type objects are the best examples of the latter phenomena \citep[e.g.][]{Audard2014}. Dusty structures in the inner circumstellar disk of young stars (e.g. UXor and AA Tau; e.g. \citealt{Hillenbran1992,Bouvier1999,Bouvier2013}) can produce periodic or aperiodic extinction events, commonly referred to as dippers, and changes in the disk geometry can modify the optical and infrared light curves on longer timescales. Flares or eclipses provide additional sources of variability.}

{Time-domain studies of individual star-forming regions have shown that YSO light curves can be separated phenomenologically using their periodicity, asymmetry, amplitude, and characteristic timescale \citep{Cody_2014}. Coordinated optical and infrared observations of NGC~2264 demonstrated that dippers, bursters, stochastic variables, quasi-periodic sources, and rotationally modulated stars occupy different regions of this parameter space; however, the correspondence between a light-curve morphology and a unique physical mechanism is not one-to-one \citep{Cody_2014}. In particular, the optical and infrared light curves of the same object may exhibit different morphologies because they probe different emitting regions and physical processes. More recent studies using K2 and \textit{Gaia} have shown that high-cadence surveys are particularly sensitive to short-timescale events, whereas longer-baselines reveal secular changes and variability modes that are difficult to detect in short campaigns \citep{Cody2018,GDR3_Chloe}.}

{\textit{Gaia} Data Release 3 provided the first full-sky catalogue of variable YSO candidates identified with \textit{Gaia} variability processing. The sample contains approximately $8\times10^4$ sources and demonstrates the potential of \textit{Gaia} in studying YSO variability on a Galactic scale \citep{Rimoldini2023, Marton2023}. The validation of this sample also showed that it should not be interpreted as a complete census of all YSOs. Its selection is based on significant variability detected during the \textit{Gaia} observation time span and is affected by the \textit{Gaia} magnitude limit, scanning-law sampling, extinction, and limited sensitivity of optical observations to deeply embedded objects \citep{Marton2023}. \textit{Gaia} DR3 consequently established a large and homogeneous population of variable YSO candidates; however, it had yet to provide a dedicated characterisation of the physical or phenomenological properties of their light curves.}

{\textit{Gaia} Data Release 4 will extend this framework by providing dedicated variability products for YSOs. In particular, the \texttt{vari\_yso} table will contain parameters derived from a Specific Object Study (SOS) dedicated to the characterisation of YSO variability. This analysis is complementary to the general supervised \citep{DR4-DPACP-258} and unsupervised \citep{DR4-DPACP-298} classification products: the latter identify sources whose time series are consistent with a YSO-like variability class; whereas the SOS YSO derives parameters describing the observed variability itself.}

{In this paper, we describe the processing method for the characterisation of the light curves of the YSO sample selected by the \textit{Gaia} variability classification module. The analysis was divided into two complementary parts. The first part used the $G$-band time series to quantify the periodicity and asymmetry of the variability and to derive characteristic timescales and amplitudes. The second part used the $G$ and $G_{\rm RP}$ time series to study the trajectory of each source in the $G$ versus $G-G_{\rm RP}$ plane. This provided a phenomenological sub-classification based on the colour--magnitude behaviour of the variability. The resulting parameters were intended to provide a homogeneous description of YSO variability across the \textit{Gaia} sample. Overall, they can be used to investigate the distributions of variability amplitudes and timescales, the relative occurrence of periodic, quasi-periodic, bursting, dipping, stochastic, and long-term behaviours, as well as the relation between variability morphology and colour--magnitude evolution. The resulting classes should be regarded as empirical descriptions of light curves, rather than as unique diagnoses of the underlying physical mechanism, especially because the sparse \textit{Gaia} sampling can affect the inferred classification \citep{Cody_2014,GDR3_Chloe}.}

\section{Input data} 
\label{sec:input_data}

The SOS YSO processing belongs to the variability pipeline of \textit{Gaia} DPAC. For a detailed description of the DR4 pipeline, we refer to Eyer et al. (in prep.).
The input sources for the SOS YSO processing were based on the general supervised classification processing step \citep{DR4-DPACP-258}. The supervised classification relied on various measures of mean colour, including: coefficients of low-resolution spectra and synthetic photometry; amplitudes in different bands; source density and median colour in the environment; source astrometry; various features derived from period search and Fourier modelling; and time series statistics and correlations, primarily in the \gmag band.
Out of the 278 million sources initially identified as variable by the General Variability Detection (GVD) classifier \citep{DR4-DPACP-244}, different classifiers assigned probability scores to 48 variability classes, including the \texttt{YSO} class. In particular, the following classes were bundled into the single \texttt{YSO} class name: CTTS, DIP, FUOR, GTTS, HAEBE, IMTTS, TTS, UXOR, WTTS, and YSO (see \citealt{DR4-DPACP-258} for details, especially for the training source references).

\subsection{Sample selection}
\label{ssec:sample_selection}

For the input to the SOS YSO pipeline, we only used the \texttt{Ovr} (one-versus-rest) classifier with the best class name \texttt{YSO} , as the other classifier (\texttt{Multiclass}) was eventually shown to be unreliable for the YSO class. We note that an inspection of the distribution of the YSOs (even for $p>0.99$) showed that the sources scattered all around the sky and largely followed scanning law artifacts. The \texttt{vari\_classifier\_result} table contains $\approx 1.4$M sources with \texttt{prob\_yso>0.5} for the \texttt{Ovr} classifier. However, we emphasize that these sources are not all classed by \texttt{classifier\_best\_class\_name = 'YSO'} \citep[see][for details]{DR4-DPACP-258}: the table contains 369,411 sources with \texttt{classifier\_best\_class\_name = 'YSO'} (\texttt{Ovr} classifier), among which 218,305 are in \texttt{vari\_yso} (which contains 218,341 sources). Out of the 36 additional sources, 28 have \texttt{prob\_yso>0.8} but a final, published \texttt{classifier\_best\_class\_name != 'YSO'}. The remaining eight sources used in training have \texttt{prob\_yso<0.5} in the \texttt{Ovr} classifier and \texttt{classifier\_best\_class\_name != 'YSO'} but had a \texttt{prob\_yso>0.8} in \texttt{OvrCv} (one-versus-rest cross-validation classifier for training sources; see \citealt{DR4-DPACP-258} for details), whose probabilities were used as input for the SOS. The SOS processing was based on a probability threshold of \texttt{prob\_yso>0.8}, corresponding to approximately 570k sources from \texttt{Ovr}, with others coming from \texttt{OvrCv}.

\subsection{Input time series}
\label{ssec:input_ts}

For DR4, we used the \gmag recomputed field-of-view (RFOV) and \grp photometric time series, after the pre-processing operator chain up to the \texttt{RemoveOutliersFaintAndBrightOperator} (hereafter, \texttt{ROFABO}), which was also used for statistical parameters, characterisation, general variability detection, and classification steps of the DR4 pipeline (see Eyer et al., in prep.).
The \gbp band was not required by the SOS YSO analysis methods. The \texttt{ROFABO} \gmag time series served as the direct input for the periodicity and asymmetry analysis described in Sect.~\ref{ssec:qm_analysis}.

The slope analysis (Sect.~\ref{ssec:slope_analysis}) requires simultaneous \gmag, \grp, and $\gmag-\grp$ data. However, \textit{Gaia}'s scanning law often produces multiple transits within a single day and not all transits have observations in every band. To address both issues, a \texttt{TimeBinningOperator}, developed for our analysis, was applied, taking as input the \texttt{ROFABO} time series for \gmag and \grp together with the \texttt{colourTimeSeriesOperator\_RFOV\_G\_RP} colour time series (see Eyer et al., in prep.).
The operator first aligns the three time series by retaining only the observations with transit IDs common to all three bands. The aligned observations are then grouped into bins, where consecutive measurements separated by less than one day are assigned to the same bin. For each bin, the binned time is the mean of the observation times and both the binned value and uncertainty are computed as the median of the values and errors within the bin. This produces binned time series for \gmag, \grp, and $\gmag-\grp$ that serve as inputs to the slope analysis.

These time series were processed by the two analysis paths described in Sect.~\ref{sec:pipeline}. Afterwards, a series of quality filters were applied (see Sect.~\ref{ssec:quality_filters}) to create the final published sample of 218,341 YSO sources.

\section{Pipeline}
\label{sec:pipeline}

The YSO module processes each source through two independent analysis paths that provide a complementary characterisation of the YSO variability. The first path quantifies the periodicity and asymmetry of the \gmag light curve using the $Q$ and $M$ variability indices (see below) introduced by \citet{Cody_2014}, building on the adaptation for \textit{Gaia} sparse time series developed in the DR3 pilot study by \citet{GDR3_Chloe}. The second path examines the correlated variations in \gmag and \grp, by fitting a line in the colour-magnitude diagram (CMD), providing a sub-classification of the dominant variability mechanism based on the slope of the fit \citep[e.g.][]{Hillenbrand2022}. Both paths run on every source in the input sample described in Sect.~\ref{sec:input_data}, and post-processing quality filters are then applied to define the final published sample (see Sect.~\ref{ssec:quality_filters}).

\subsection{Periodicity and asymmetry analysis}
\label{ssec:qm_analysis}

The analysis presented here characterises the \gmag light curve of each source through a sequence of steps. First, sources are filtered based on a magnitude-dependent minimum epoch count derived from bootstrapping simulations on constant stars (Sect.~\ref{sssec:min_epochs}). For sources passing this selection, a characteristic variability timescale is estimated (Sect.~\ref{sssec:timescale}). The light curve is then phase-folded to the adopted timescale and a waveform is constructed using a Savitzky-Golay filter (Sect.~\ref{sssec:waveform}). Finally the $Q$ and $M$ variability indices are computed and used to assign each source to a morphological variability class (Sect.~\ref{sssec:morphology}). 

\subsubsection{Index definitions}
\label{sssec:index_definitions}

The established $Q$/$M$ framework \citep{Cody_2014} characterises a light curve along two axes. The asymmetry index $M$ (\texttt{asymmetry\_index\_g}) measures how the brightness extremes deviate from the median via

\begin{equation}
    M = \frac{ \langle m_{10\%} \rangle - m_{50\%}}{\sigma_m},
    \label{eq:mindex}
\end{equation}

\noindent where $\langle m_{10\%} \rangle$ is the mean of the upper and lower deciles of the light curve, $m_{50\%}$ is the median magnitude, and $\sigma_m$ is the standard deviation. Working in magnitudes, positive values indicate dipping behaviour, negative values indicate bursting, and values near zero correspond to symmetric variability. The $M$ index does not require a timescale and is computed for all sources that pass the epoch selection described below. The periodicity index $Q$ (\texttt{periodicity\_index\_g})  quantifies how well a repeating waveform describes the light curve as

\begin{equation}
    Q = \frac{\sigma_r^2 - \langle \sigma^2 \rangle}{\sigma_m^2 - \langle \sigma^2 \rangle},
    \label{eq:qindex}
\end{equation}

\noindent where $\sigma_r^2$ is the variance of the residuals after subtracting an estimated waveform from the phase-folded light curve, $\sigma_m^2$ is the variance of the original light curve, and $\langle \sigma^2 \rangle$ is the mean of all squared photometric uncertainties. Values near zero indicate a highly periodic signal, while values near unity reflect stochastic variability. In contrast to $M$, computing $Q$ requires a characteristic timescale (Sect.~\ref{sssec:timescale}) and a waveform estimate (Sect.~\ref{sssec:waveform}).

The $Q$/$M$ analysis is focussed on the \gmag band for DR4, with an extension to other bands planned for DR5. Below we describe the main processing steps and highlight the changes with respect to the pilot DR3 study in \citet{GDR3_Chloe}.

\subsubsection{Minimum number of epochs}
\label{sssec:min_epochs}

The reliability of the variability indices depends on having a sufficient number of photometric measurements. Following \citet{GDR3_Chloe}, we determined the minimum number of \gmag epochs through bootstrapping simulations on constant stars. The interquartile range (IQR; in magnitude), chosen for its insensitivity to outliers, is tracked as epochs are randomly removed, while the minimum epoch count is defined as the value for which 95\% of bootstrapped realisations deviate by less than $1\sigma$ (34.1\%) from the original IQR. This threshold provides a balance between ensuring stable indices for the majority of light curves, while retaining a sufficiently large sample. Since photometric noise depends on magnitude, the analysis is performed in magnitude bins. We refer to Appendix~A of \citet{GDR3_Chloe} for a detailed description of the methodology and threshold exploration.

The main improvement for DR4 is the use of an all-sky sample of constant stars ($47,201$) from the \texttt{GVD\_Merged\_trainingset} catalogue \citep{DR4-DPACP-244}, replacing the \textit{Gaia} Andromeda Photometric Survey \citep[GAPS;][]{Evans23} field used in the DR3 pilot study. The adopted thresholds, derived from the bootstrap analysis are 38 epochs for $G < 11$ mag, 54 epochs for $11 \leq G < 12$ mag, and 38 epochs for $G \geq 12$ mag. A known instrumental feature near $G \approx 12$ requires a higher epoch count in both data releases \citep{GDR3_Chloe}, but it is narrower in DR4. Compared to the DR3 thresholds of 62 epochs for $9.5 \leq G \leq 13.5$ and 31 otherwise, the DR4 values are generally lower, reflecting the longer time baseline and improved photometric calibration.

\subsubsection{Timescale estimation}
\label{sssec:timescale}

Computing the $Q$ index requires a characteristic variability timescale. We followed the two-step approach of \citet{GDR3_Chloe}, where a periodic timescale is first estimated via the generalised Lomb-Scargle (GLS) periodogram \citep{2009A&A...496..577Z} and if no significant periodicity is detected, an aperiodic timescale is derived from the structure function (SF).

The GLS periodogram was computed with inverse-squared-error weighting by photometric uncertainties, as in \citet{GDR3_Chloe}. For DR4, we adopted a fully fixed frequency grid with $f_{\rm min} = 0.001$ d$^{-1}$, $f_{\rm max} = 2.5$ d$^{-1}$ (periods from ${\sim}1000$ d to 0.4 d) and a step of $\Delta f = 5 \times 10^{-5}$ d$^{-1}$. In the DR3 pilot study, the frequency grid was computed dynamically per source, while for DR4, a fixed grid was adopted to enable the GPU-accelerated periodogram computation used in the DR4 pipeline, while also ensuring homogeneity across the sky. The finer frequency step compared to DR3 also helps filter out spurious frequencies. The false alarm probability (FAP) of the highest peak is evaluated with the \citet{Baluev2008} method and used to assess whether the detected period is significant (the adopted FAP threshold for DR4 was 0.001; see below). For sources without significant GLS detection, an aperiodic timescale is derived by fitting a uni-modal variability model to the structure function \citep{Hughes1992, Roelens2017, GDR3_Chloe} via
\begin{equation}
    \mathrm{SF} \left( \tau \right) = \frac{1}{N(\tau)} \sum_{i>j}{(m_i - m_j)^2} = C_0 + C_1 \left( 1 - e^{-\tau / t_0} \right),
    \label{eq:sf_model}
\end{equation}

\noindent where $N(\tau)$ is the number of pairs, $\tau=t_i-t_j$ is the time separation between each pair, and $m_i - m_j$ is their magnitude difference, $C_0$ captures the measurement noise floor, $C_1$ the variability amplitude, and $t_0$ the characteristic turnover timescale. The SF is computed from all pairwise time lags of the \gmag light curve and then binned in $\log_{10}$ space before fitting. Bin centres are uniformly spaced with a resolution of 0.1 dex. For each bin, the SF value is the mean of all pairs falling within it, and the uncertainty is estimated as the standard deviation of the SF values in the bin divided by the square root of the number of pairs. Bins containing fewer than three pairs are iteratively expanded by symmetrically widening their boundaries in steps of 0.02 dex (20\% of the resolution) up to a maximum of 0.3 dex (three times the original resolution). If a bin still contains fewer than three pairs after reaching the maximum width, it is discarded. The model was fitted using MIGRAD minimisation \citep{James1975} with a reduced-$\chi^2$ cost function in $\log_{10}$ space and parameter bounds of $t_0 \in [0.4,~2500]$ d, $C_0 \in [10^{-9},~10^{-1}]$, and $C_1 \in [10^{-5},~100]$. The SF fit is accepted if all fitted parameters are finite and fall within the specified bounds.

If the GLS FAP is below the threshold of 0.001, the corresponding period is adopted as the characteristic timescale (\texttt{timescale\_g}) and the method is recorded (\texttt{timescale\_method\_g}). Otherwise, the SF timescale is used if the fit produced finite parameters within the allowed bounds. If neither method yields a valid result, no timescale is assigned and only the $M$ index is computed. The peak-to-peak amplitude of the light curve is stored for all sources (\texttt{amplitude\_g}). Sources whose adopted timescale exceeds 250 d are classified as long-trend (L) variables. This threshold ensures that all sources for which the $Q$ index is computed have at least seven or eight variability cycles covered within the typical DR4 light curve duration of 1800-2000 d, providing a robust basis for waveform estimation.

Compared to 
\citet{GDR3_Chloe}, four main changes were made. First, the GLS FAP threshold was tightened from 0.01 to 0.001, requiring stronger evidence of periodicity prior to adopting a GLS timescale. Second, a design choice in the adaptive binning implementation of the pilot study prevented the bin expansion from being triggered in most cases, resulting in regular (non-adaptive) binning. This has been revised for DR4 with a fully functional adaptive scheme as described above. Third, the cost function for the SF model fit has been changed from a sum of squared residuals normalised by the variance of the data to reduced $\chi^2$ in $\log_{10}$ space, which better accounts for the per-bin uncertainties. Fourth, the long-trend threshold has been changed from half of the light curve duration to a fixed value of 250 d. The duration-dependent criterion used in the pilot study was inhomogeneous across the sky due to \textit{Gaia}'s scanning law and allowed for only about two variability cycles for waveform estimation. The fixed threshold adopted for DR4 removed both limitations.

\subsubsection{Waveform estimation}
\label{sssec:waveform}

For sources with a timescale below the long-trend limit, the \gmag light curve was phase-folded and a waveform was estimated using a Savitzky-Golay filter \citep{SavGol1964} adapted for unevenly spaced data, with a window size of 25\% of the number of epochs and a second-order polynomial. These parameters all remained unchanged from \citet{GDR3_Chloe}. The residual curve, obtained by subtracting the waveform from the phase-folded data, was used to compute the $Q$ index via Eq.~\ref{eq:qindex}. 

\subsubsection{Morphological classification}
\label{sssec:morphology}

\begin{table}[!b]
\caption{Morphological variability classes.}
\label{tab:qm_classes}
\centering
\begin{tabular}{llll}
\hline\hline
Class & Name & $Q$ range & $M$ range \\
\hline
\texttt{P}   & Strictly periodic       & $< 0.11$              & $|M| \leq 0.25$ \\
\texttt{EB}  & Eclipsing binary   & $< 0.11$              & $M > 0.25$ \\
\texttt{QPS} & Quasi-per. symmetric     & $0.11 - 0.61$ & $|M| \leq 0.25$ \\
\texttt{QPD} & Quasi-per. dipper   & $0.11 - 0.61$ & $M > 0.25$ \\
\texttt{APD} & Aperiodic dipper        & $> 0.61$              & $M > 0.25$ \\
\texttt{B}   & Burster                 & $> 0.11$              & $M < -0.25$ \\
\texttt{S}   & Stochastic              & $> 0.61$              & $|M| \leq 0.25$ \\
\texttt{L}   & Long-trend              & \multicolumn{2}{c}{timescale $> 250$\,d} \\
\hline
\end{tabular}
\tablefoot{Classification thresholds on the periodicity index $Q$ and asymmetry index $M$ as defined by \citet{Cody_2014}. 
}
\end{table}

Based on the computed $Q$ and $M$ values, each source is assigned to one of the seven classes of morphological variability using the thresholds defined by \citet{Cody_2014} and adopted without modification in both \citet{GDR3_Chloe} and the present work. We refer to \citet{GDR3_Chloe} for a detailed discussion of the physical mechanisms associated with each class and their relation to disk properties and accretion indicators. The class definitions and their threshold boundaries are summarised in Table~\ref{tab:qm_classes}, with the assigned class stored as \texttt{periodicity\_asymmetry\_class\_g}. An eighth class was added when the timescale was longer than 250 days (see above).

\subsection{Magnitude-slope analysis}
\label{ssec:slope_analysis}

The second analysis path characterises YSO variability through the correlated variations in brightness and colour. Different physical mechanisms driving YSO variability produce distinct tracks in the CMD \citep[see e.g.][]{Carpenter2001, Hillenbrand2022, Venuti2021}. For example, variable line-of-sight extinction causes correlated reddening and dimming along the extinction vector, while accretion-driven variability produces CMD tracks that are significantly steeper than the extinction vector. Fitting a straight line to the distribution of data points in the ($\gmag - \grp, \gmag$) CMD and measuring the slope of this fit therefore provides a diagnostic of the dominant variability mechanism.

The slope analysis operates on the binned \gmag, \grp, and $\gmag-\grp$ time series described in Sect.~\ref{ssec:input_ts}. The $\gmag-\grp$ colour is a better tracer over $\gbp-\grp$  for YSO which are usually red. For each source, the analysis proceeds in three stages: i) outlier rejection is applied to the CMD to exclude residual problematic observations; ii) a straight line is fitted to the CMD distribution using Orthogonal Distance Regression (ODR); iii) the fitted slope is converted to an angle and used to assign a classification label based on empirically defined thresholds.

\subsubsection{Outlier rejection}
\label{sssec:outlier_rejection}

Visual inspection revealed that the final time series used by the slope analysis, despite having passed through the full pre-processing operator chain described in Sect.~\ref{sec:input_data}, occasionally still contains isolated outlier observations. With a median of only 33 points per source in the binned time series compared to 79 in the original \gmag time series, even a single outlier can have a large impact on the fitted slope, making soft-weighting approaches insufficient. We therefore applied a hard outlier rejection prior to fitting using the Mahalanobis distance \citep{Mahalanobis1936} in the ($\gmag-\grp$, \gmag) plane. The sample mean and covariance matrix were computed from the binned data points, whereas points whose squared Mahalanobis distance exceeds 16.3 were removed. Under a bivariate Gaussian assumption, this threshold corresponds to the 99.97th percentile of the $\chi^2(2)$ distribution, retaining all but the most extreme outliers (see Sect.~15.18 of \citet{2026gdr4.reptE..15A} for an example of the outlier rejection process). 

\subsubsection{Slope fitting}
\label{sssec:slope_fitting}

A straight line $G = m \cdot \left( G - G_{\rm RP} \right) + c$ was fitted to the CMD distribution after outlier rejection. Because both the colour (\gmag$-$\grp) and the magnitude (\gmag) carry measurement uncertainties, an ordinary least-squares regression (which attributes all errors to the dependent variable) would produce biased slope estimates. We therefore used an ODR, which minimises the weighted orthogonal distances from the data points to the fitted line, treating both axes symmetrically \citep[see also][]{Hillenbrand2022}. 

The fitting was performed using iteratively reweighted non-linear least squares with a Levenberg-Marquardt optimiser. At each iteration, the per-point weight was updated based on the current slope estimate $m$ and the individual measurement errors, $\sigma_{x,i}$ and $\sigma_{y,i}$, with the variance of the orthogonal residual approximated as $\left( m^2 \sigma_{x,i}^2 + \sigma_{y,i}^2 \right) / \left(m^2 + 1 \right)$. The reweighting loop iterates until the change in slope falls below $10^{-6}$ or a maximum of 20 iterations is reached. After convergence, the parameter covariance matrix is rescaled by the reduced $\chi^2$ to obtain realistic uncertainty estimates. For sources where the covariance matrix is singular (typically near-vertical CMD distributions), a fallback strategy swaps the axes, re-fits, and transforms the result back to the original parametrisation. The fitted slope, $m$, was converted to an angle $\theta = \arctan(m)$ in radians.

\subsubsection{Slope classification}
\label{sssec:slope_classes}

A classification label (\texttt{colour\_label}) was assigned only to sources satisfying three reliability criteria designed to ensure that the slope would be physically meaningful: at least 20 binned data points, a peak-to-peak \gmag amplitude exceeding 0.1 mag, and a Spearman correlation between \grp and \gmag of at least 0.9. We note that the slope value (\texttt{slope\_gvs\_g\_rp}) and its uncertainty (\texttt{slope\_gvs\_g\_rp\_error}) are published for all sources, allowing users to apply their own selection criteria independently of our classification.

We analysed the joint distributions of the $Q$/$M$ indices and the fitted slope values. We then visually inspected several hundred light curves and CMDs to define the following slope categories based on the value of $\theta$ (in radians) as follows.
\begin{itemize}
\item Short brightening (\texttt{SB}), $1.1 \leq \theta < 1.3$: burster-like behaviour with brief increases in brightness;
\item Fluctuating accretion (\texttt{FA}), $1.3 \leq \theta < 1.38$: alternating short brightening and dimming events producing approximately symmetric light curves;
\item Intermediate (\texttt{I}), $1.38 \leq \theta < 1.48$: a mixture of \texttt{FA} and \texttt{CI} characteristics;
\item colour-independent variable (\texttt{CI}), $\theta \geq 1.48$: large-amplitude \gmag\ variability combined with relatively small \grp\ variability, resulting in a near-vertical distribution in the CMD. $\theta = 1.57=\pi/2$ corresponds to a vertical line (i.e. no colour change).
\end{itemize}

We note that sources with $\theta < 1.1$ were not assigned a slope classification label. Figure~\ref{fig:slope_cat} provides examples of re-binned time series and CMDs for each of the slope categories.

\subsection{Post-processing quality filters}
\label{ssec:quality_filters}

As introduced in Sect.~\ref{sec:input_data}, after processing all input sources through the two analysis paths, we applied a series of filters to define the final sample of YSO candidates published in the \texttt{vari\_yso} table. A first filter was based on the \textit{Gaia} Image Parameter Determination (IPD) and excess factor correlation coefficients and the number of common pairs between \gmag and the XP (BP or RP) photometry, provided in the \texttt{spurious\_signal} table. We refer to Section 15.19 of the DR4 documentation \citep{2026gdr4.reptE..15A} for a detailed explanation of these coefficients.

Specifically, we required $|\texttt{phot\_g\_corr\_ipd}| < 0.41$ combined with either $|\texttt{phot\_g\_corr\_exf}| < 0.8$ and $\texttt{phot\_g\_nobs\_common\_xp} \geq 10$, or $\texttt{phot\_g\_nobs\_common\_xp} < 2$. The requirement of at least ten correlation points removes discrete features in the \texttt{phot\_g\_corr\_ipd} vs \texttt{phot\_g\_corr\_exf} plane. Sources satisfying the IPD criterion, but lacking excess factor measurements were retained, since the $Q/M$ analysis only requires the \gmag time series and these sources might still contribute meaningful variability parameters to the final catalogue. This filter removed a significant fraction of sources affected by spurious signals ($\approx 40\%$ cut; see \citet{Holl2023} for more details).

A second filter was included for time series significantly affected by spurious signal variability due to the scanning law. We made a number of cuts involving the ecliptic latitude for narrow ranges in the GLS periodogram (see \citealt{Holl2023}), for sources for which a GLS period was found in the $Q/M$ analysis. For those sources where no GLS method was adopted (i.e. the structure function approach was used), we kept sources that had a variability amplitude in \gmag (from the $Q/M$ analysis) or had a correlation coefficient in the re-binned $\gmag$ and $\gmag-\grp$ time series. This removed another 4\% of sources. The effect of the cut can be seen in Fig.~\ref{fig:timescaleGLS} where several peaks are effectively removed in the distribution of GLS timescales.

A third filter ensured parallax quality with $\varpi/\sigma_\varpi > 5$, corresponding to a positive parallax with relative parallax uncertainty of 20\%. We also included an ad hoc quality cut in the $G$ vs $\varpi$ plane: $\exp(-0.3\times(\gmag-15)-1)<\varpi$, where \gmag refers to the median $G$-band of the time series. These two cuts further removed about 16\% of sources. Finally, fewer than 200 sources that overlapped with other SOS work packages and were identified as non-YSO were removed from the sample (see Sect.~\ref{ssec:overlap}). The final \texttt{vari\_yso} table contains 218,341 YSO candidate sources.

\begin{figure*}[!th]
    \centering
    \includegraphics[width=.49\textwidth]{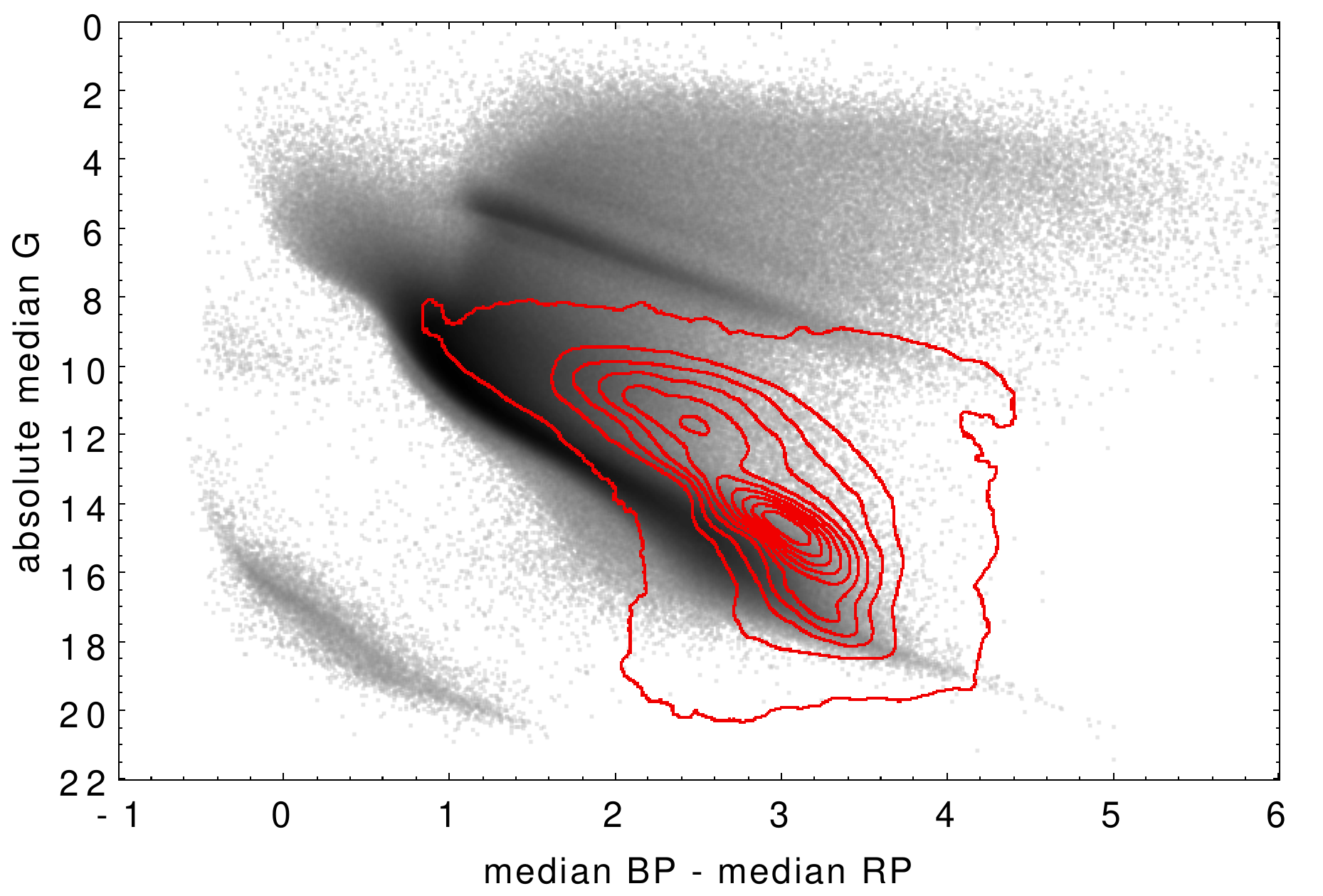}\hfill
    \includegraphics[width=.49\textwidth]{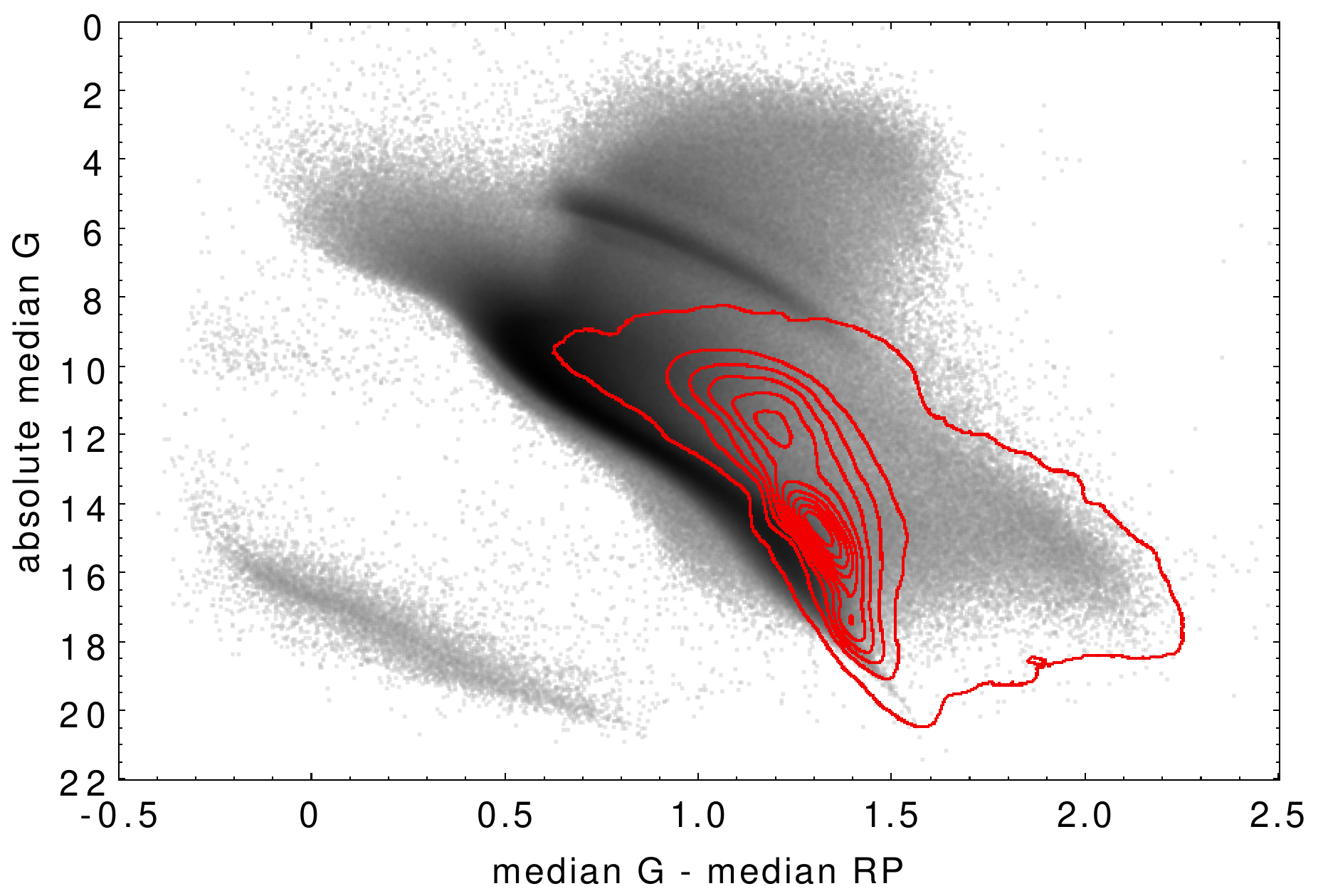}
    \caption{CMDs with \gbp-\grp (left) and \gmag-\grp (right) for the x axis with the YSOs shown in contours on top of a background sample of constant sources in grey. The contours used a linear density scale with 10 levels, zero point of 0.1 and smoothing factor of 20.}
      \label{fig:CMD}
\end{figure*}
\section{Results}

\subsection{General properties of the SOS YSO sample}

Figure~\ref{fig:CMD} shows the observed (i.e. uncorrected for extinction) CMD of the YSO sources as contours using the \gbp-\grp colour (left panel) and \gmag-\grp colour (right panel), on top of a set of constant sources \citep{DR4-DPACP-244}. Most of the sources are found above the main sequence, as can be expected from YSOs. The \gmag-\grp colour is a better proxy for YSOs due to their usually redder colours, especially at the faint end. In particular, the \gbp time series becomes less reliable due to little signal, leading to \gbp-\grp colours (using the median of the time series) that put the sources below the main sequence where cataclysmic variables are often found. In our sample, about 1,000 sources fall between the white dwarf sequence and the main sequence in the \gbp-\grp CMD, and are then `pushed' to high \gmag-\grp ($>2.5$ mag) values, indicating that these sources are very red and, thus, likely YSOs. Indeed cross-matching with SIMBAD retrieves about 170 sources, with the vast majority being \texttt{OrionV*} type, with a few \texttt{YSO}, \texttt{YSO\_Candidate}, or \texttt{TTauri*}. The few other types ($\approx 10\%$ of the cross-matches) found are mainly \texttt{Galaxy}, \texttt{Star} types.

Furthermore, the SOS YSO sample has a small subset of sources ($\approx 1,400$) that overlaps with the reddened tail of the red clump, likely indicating that there is some contamination. While we initially considered a cut based on the colour and  magnitude (observed or absolute), we eventually {discarded this option to ensure that known YSOs were not removed. Using a cross-match with SIMBAD, we indeed observe that many sources are of \texttt{Star} type, but there are still several \texttt{YSO}, \texttt{YSO\_Candidate}, \texttt{OrionV*} types as well.

We note that a fraction of YSO sources ($\approx 11,750$) are located at \gmag-\grp $= 1.7-2.3$, in a similar fashion as constant stars (Fig.~\ref{fig:CMD}, right panel). Most of these sources fall on or close to the main sequence in the \gbp-\grp $= 2.4-3.6$ range (with a few sources below the main sequence; see above), and several are located above the main sequence \gbp-\grp $= 2.4-4.5$, where YSOs (but also highly reddened main sequence objects) are expected. The sky distribution of these $\approx 11,750$ sources follows both the Galactic mid plane and the typical location of star-forming regions. A cross-match with SIMBAD within 1\arcsec retrieves about 1,000 sources, with several \texttt{Star}, \texttt{RSCVnV*} or \texttt{Star}, or \texttt{LongPeriodV*\_Candidate} (and a few others) types, but many of \texttt{YSO}, \texttt{YSO\_Candidate}, \texttt{OrionV*}, \texttt{TTauri*} types.

Overall, cross-matching with SIMBAD with a 1\arcsec\ radius gives 60,637 sources for the full \texttt{vari\_yso} sample. Most of the objects are of \texttt{YSO}, \texttt{YSO\_Candidate}, \texttt{OrionV*}, \texttt{TTauri*} types, but contamination is clearly present (see above), in particular with \texttt{Star}, and to a much smaller extent to different magnetically active stars. Table~\ref{table:simbad} provides the details of the frequencies for the SIMBAD main types.

\begin{figure*}
    \centering
    \includegraphics[width=0.9\textwidth]{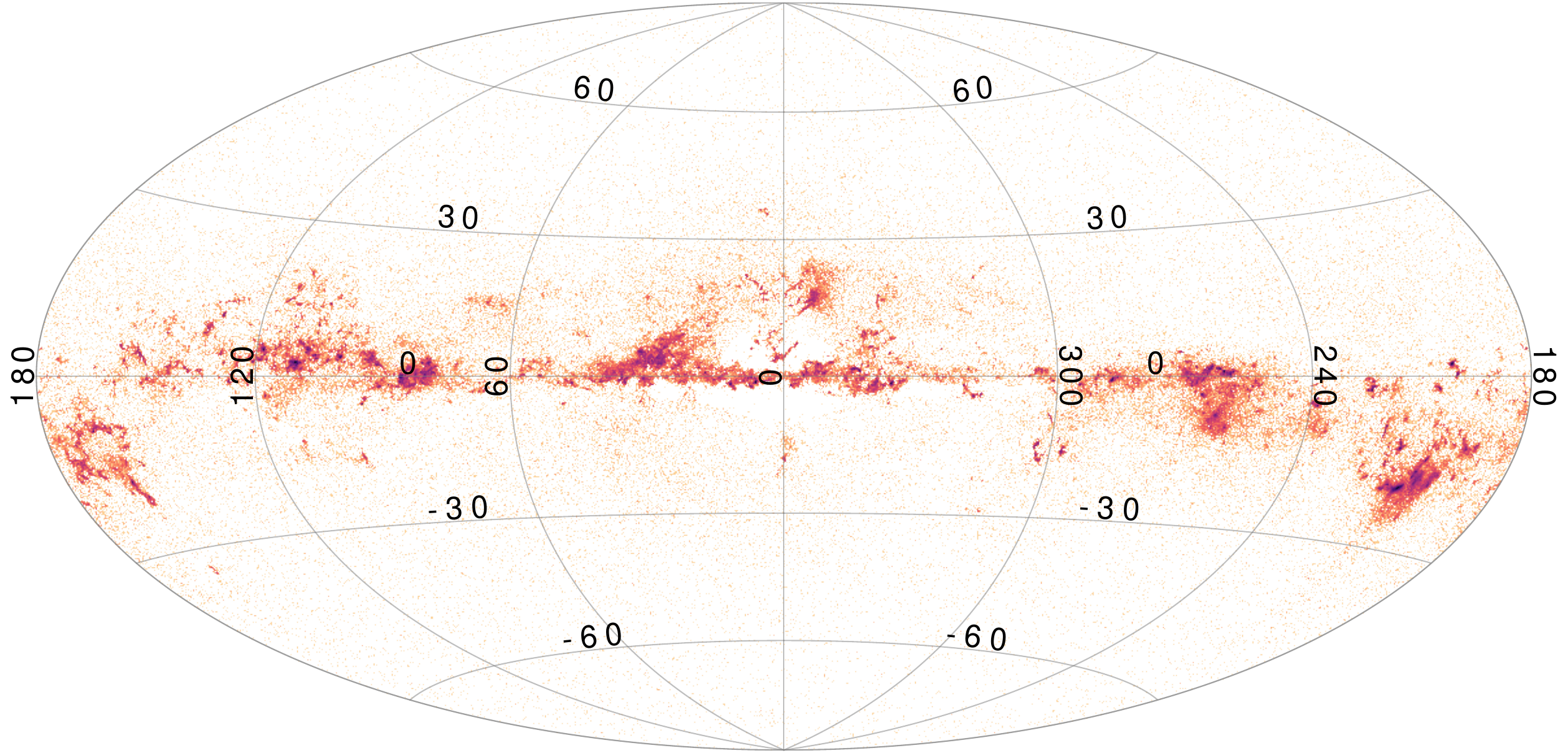}
    \caption{Galactic distribution in Aitoff projection for the SOS YSO sources. A density log scale was used in \topcat.
    } 
    \label{fig:galactic}
\end{figure*}

Figure~\ref{fig:galactic} shows the Galactic distribution of the SOS YSO sources. The main star-forming regions are clearly detected, such as Orion, Taurus, Perseus, Ophiuchus, and the Sco-Cen association in general. In addition, several sources are located in the Galactic plane. While contamination is possible (and likely), a cross-match with SIMBAD in the small Galactic plane strip located close to the Galactic center shows a significant number of YSO-related main types, with parallaxes of $1-2$ kpc. The Galactic center region also shows a clear deficit in sources, likely due to extinction. We note that this deficit already existed in the 570k input sources (classified sources with \texttt{prob\_yso>0.8}), thus it was not introduced by our filtering cuts.

\begin{figure}
    \centering
    \includegraphics[width=\columnwidth]{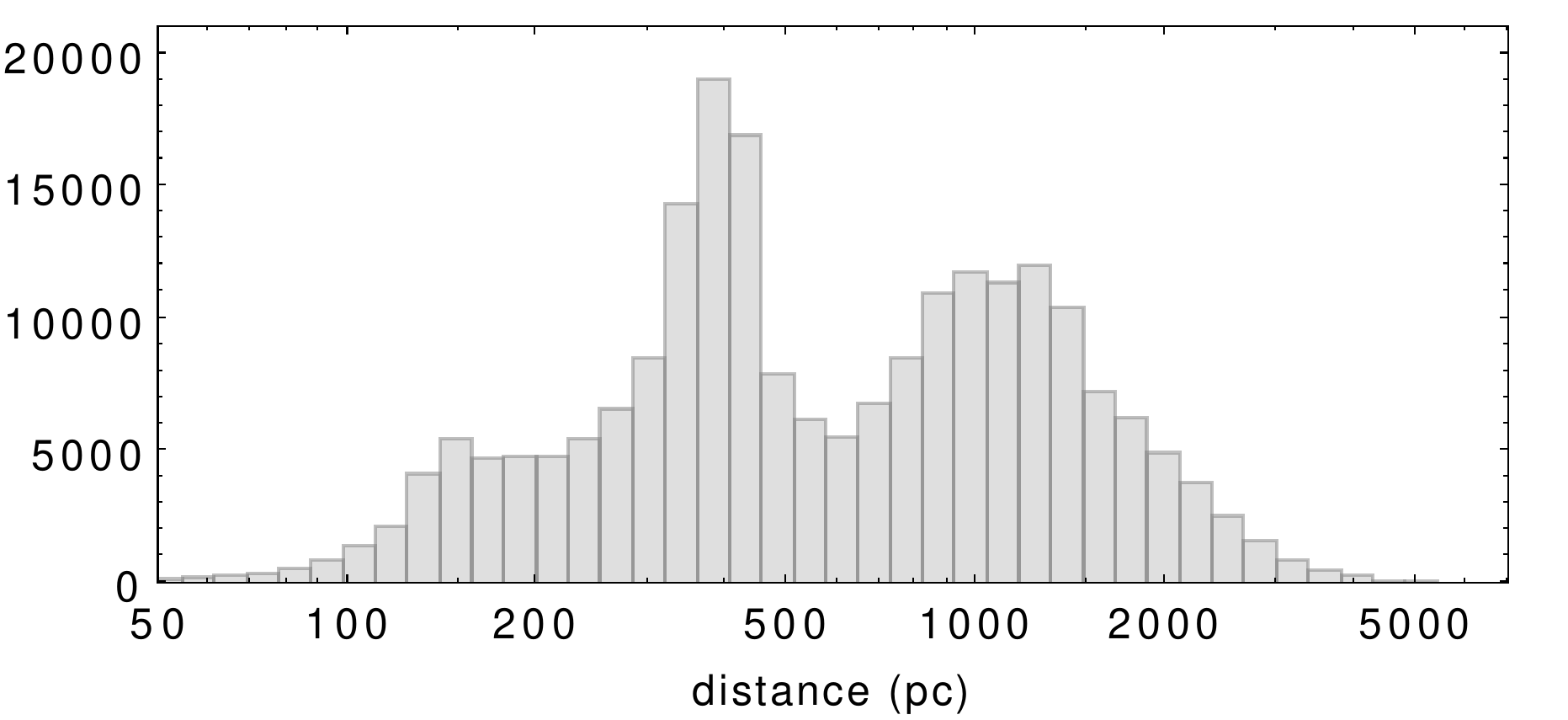}
    \caption{Distribution of distances ($d = 1 / \varpi$) for the SOS YSOs.}
    \label{fig:distances}
\end{figure}

We used a simple conversion from parallax to distance of $d = 1/\varpi$, which is not strictly correct, but our sources display positive parallaxes above 0.2 mas and relative uncertainties lower than 20\%. Therefore, the approximation is generally sufficient. Using this conversion, we obtained the distribution of the SOS YSO sources, as shown in Fig.~\ref{fig:distances}. Similarly to what is shown in Fig~\ref{fig:galactic}, the peaks reveal the presence of the main star-forming regions: Taurus-Ophiuchus-Sco Cen at 100-200~pc, Orion+Vela+Aquila+Polaris flare+Lacerta+Perseus for 300-500~pc, and beyond (>1~kpc). With a 20\% relative uncertainty in $\varpi$, at 1~kpc, this corresponds to 200~pc. Thus, the sky distribution for the range $700-2000$~pc still shows objects located in closer star-forming regions; however, the main distribution of sources is along the Galactic plane. The histogram distribution declines beyond 1.5~kpc, with a maximum around 5~kpc. Conversely, there are 2,458 sources with distances below 100~pc. Using a cross-match with SIMBAD, 718 are retrieved, and 95\% of them have main types \texttt{Low-Mass*}, \texttt{Star}, or \texttt{EmLine*}, and a few more types, with only 31 sources with \texttt{YSO\_Candidate} (11), \texttt{OrionV*}  (10; e.g.  HD 112245, EI, EM and EP Cha in the $\eta$ Cha cluster), and \texttt{TTauri*} (7; e.g. ZZ Tau, V518 Ori, MP Mus), and \texttt{YSO} (2). Therefore, most of the nearby objects are contaminated by nearby M dwarfs or brown dwarfs.

\subsection{Variability characteristics}
\label{sec:varichar}

\subsubsection{Morphological classes}
\label{sssec:res_classes}

Figure~\ref{fig:qm} shows the distribution of $Q/M$ values for the SOS sample. The GLS method provides most of the $Q$ values below 0.7, while the SF method mainly drives the larger $Q$, as expected since lower $Q$ values refer to periodic variables while $Q>0.7$ traces aperiodic variability that the SF can better handle. The distribution further shows more frequent asymmetric time series for larger $Q$, as expected for non-periodic objects displaying bursts or dips. Figure~\ref{fig:class_examples} provides examples of light curves for each morphological variability class.

\begin{figure}[!h]
    \centering
    \includegraphics[width=\columnwidth]{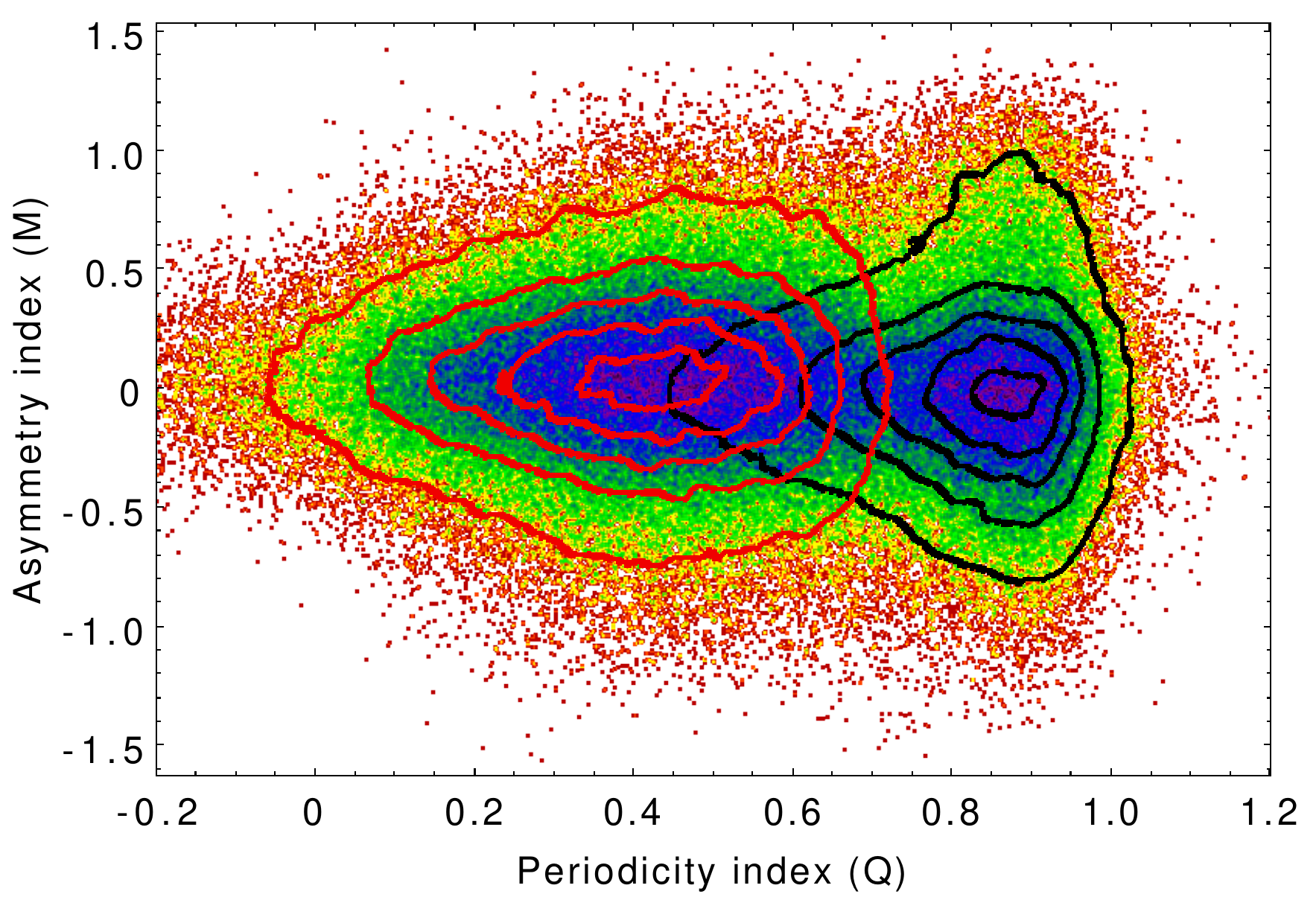}
    \caption{Periodicity ($Q$) vs asymmetry ($M$) distribution density log scale) for the SOS YSOs. The contours are for the GLS (red) and for the SF origins (black), using 5 levels, smoothing factor 20 and zero point of 0.5 in \topcat. A few sources have $Q<0$ or $Q>1$, but the majority of sources are located in $Q=0-1$. }
    \label{fig:qm}
\end{figure}

A morphological class was assigned to 207,875 sources, 95.2\% of the catalogue. Of the remaining 10,466, some 4376 did not meet the minimum epoch requirement described in Sect.~\ref{sssec:min_epochs} and were not processed by the $Q/M$ path at all, although they still received a slope and a correlation coefficient from the independent colour-magnitude analysis. These are faint, sparsely sampled sources, with a median $G$ of 19.1 and a median of 29 epochs against 17.8 and 79 for the catalogue as a whole. A further 45 sources were processed but yielded no acceptable timescale from either method, so only their $M$ index is available. The remaining 6045 have a $Q$ index that falls outside the range covered by the classification thresholds, 4390 with $Q<0$ and 1655 with $Q>1$, which we discuss in Sect.~\ref{ssec:q_reliability}.

Table~\ref{tab:class_freq} gives the frequency of each class together with the corresponding values from the DR3 pilot study \citep{GDR3_Chloe}. Here, \texttt{QPS} variability remains the most common mode, but several classes differ substantially. In particular, \texttt{S} is almost four times more frequent than in DR3 (19.4\% against 5.3\%) and \texttt{APD} more than twice (8.4\% against 3.9\%), while \texttt{QPS} falls from 33.7\% to 26.1\% and \texttt{QPD} from 19.3\% to 11.1\%. These shifts follow from the changes to the timescale estimation described in Sect.~\ref{sssec:timescale}, which all act in the same direction. The tighter FAP threshold (0.001 against 0.01) and the longer DR4 baseline both make it harder for a marginal periodogram peak to be accepted; thus, borderline DR3 sources can thus be resolved as better when they are periodic or as more confidently when they are aperiodic; in addition, more of them are passed to the SF. The SF fit is, in turn, accepted whenever its parameters are finite and within bounds, which is where the pilot study additionally discarded sources near the parameter limits. This was deliberate choice made so that a YSO candidate would not be dropped from the catalogue merely because its timescale was poorly constrained, while the affected sources can also be filtered out by the user (Sect.~\ref{sssec:res_timescales}). The resulting SF-derived population occupies the high-$Q$ region and is classified as S or APD, rather than QPS. The doubling of the P class, from 1.0\% to 2.1\% is the counterpart of the same effect.

We verified that these differences were not caused by noise-dominated sources. The last column of Table~\ref{tab:class_freq} gives the composition after removing sources whose variability is only marginally above the photometric noise, using the criterion described in Sect.~\ref{ssec:q_reliability}. The frequencies change by at most 3.5 percentage points, far less than the differences with respect to DR3.

\begin{table}[!t]
\caption{Morphological class frequencies.}
\label{tab:class_freq}
\centering
\begin{tabular}{lrrrr}
\hline\hline
Class & $N$ & DR4 & DR3 & $R\geq2$ \\
      &     & (\%) & (\%) & (\%) \\
\hline
\texttt{P}   &  4\,465 &   2.1 &   1.0 &   1.8 \\
\texttt{EB}  &  1\,182 &   0.6 &   0.5 &   0.6 \\
\texttt{QPS} & 54\,213 &  26.1 &  33.7 &  27.3 \\
\texttt{QPD} & 22\,973 &  11.1 &  19.3 &  12.9 \\
\texttt{APD} & 17\,413 &   8.4 &   3.9 &   9.1 \\
\texttt{B}   & 36\,037 &  17.3 &  18.6 &  19.2 \\
\texttt{S}   & 40\,305 &  19.4 &   5.3 &  15.9 \\
\texttt{L}   & 31\,287 &  15.1 &  17.6 &  13.2 \\
\hline
Total & 207\,875 & 100.0 & 100.0 & 100.0 \\
\hline
\end{tabular}
\tablefoot{Percentages are relative to the number of sources with an assigned class. DR3 values are the full-sample frequencies of \citet{GDR3_Chloe}. The last column gives the composition after removing sources with $R<2$ (see Sect.~\ref{ssec:q_reliability}), renormalised to the 167,842 retained sources.}
\end{table}

\subsubsection{Timescales and amplitudes}
\label{sssec:res_timescales}

\begin{figure}[!t]
    \centering
    \includegraphics[width=\columnwidth]{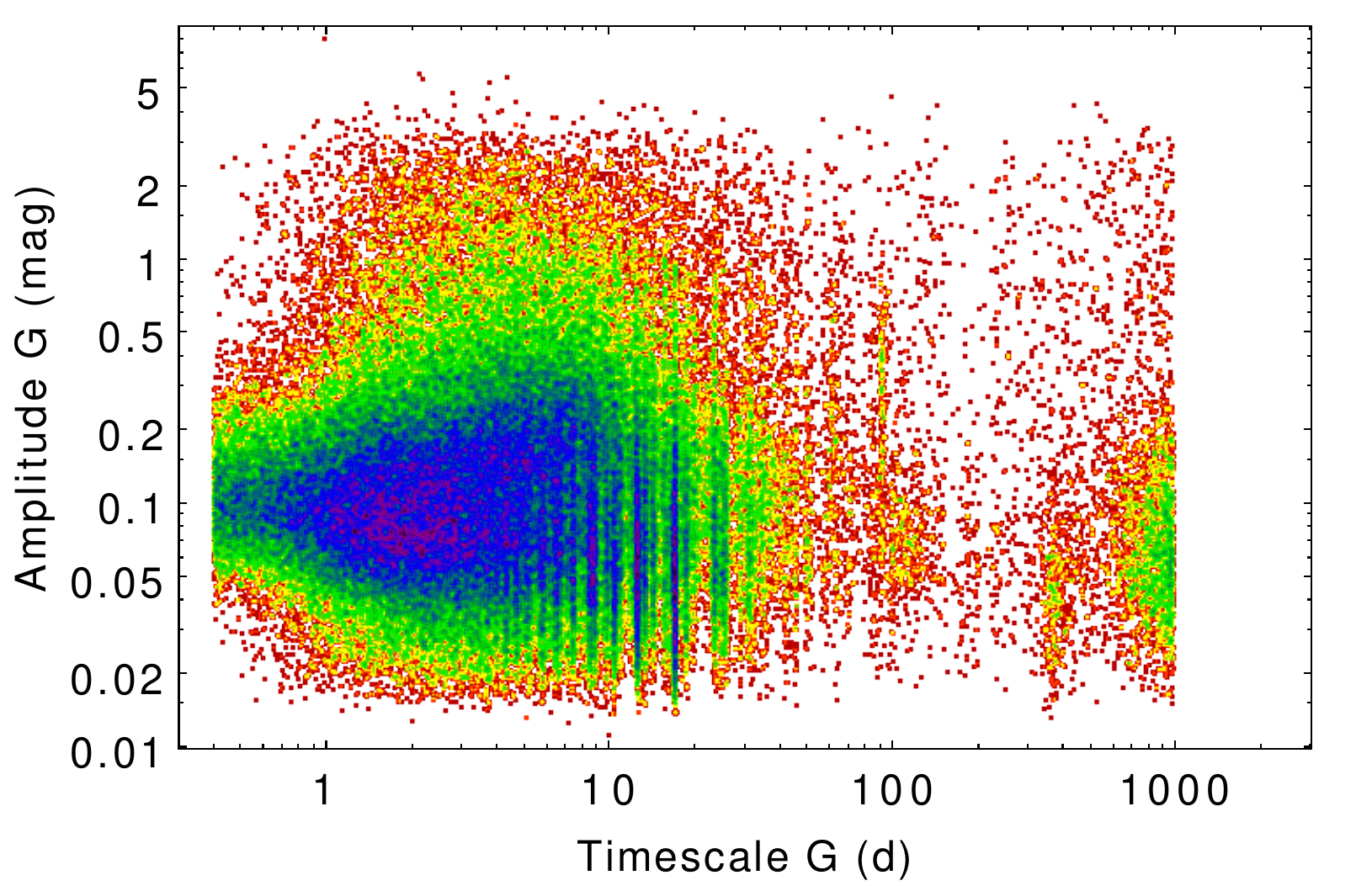}
    \includegraphics[width=\columnwidth]{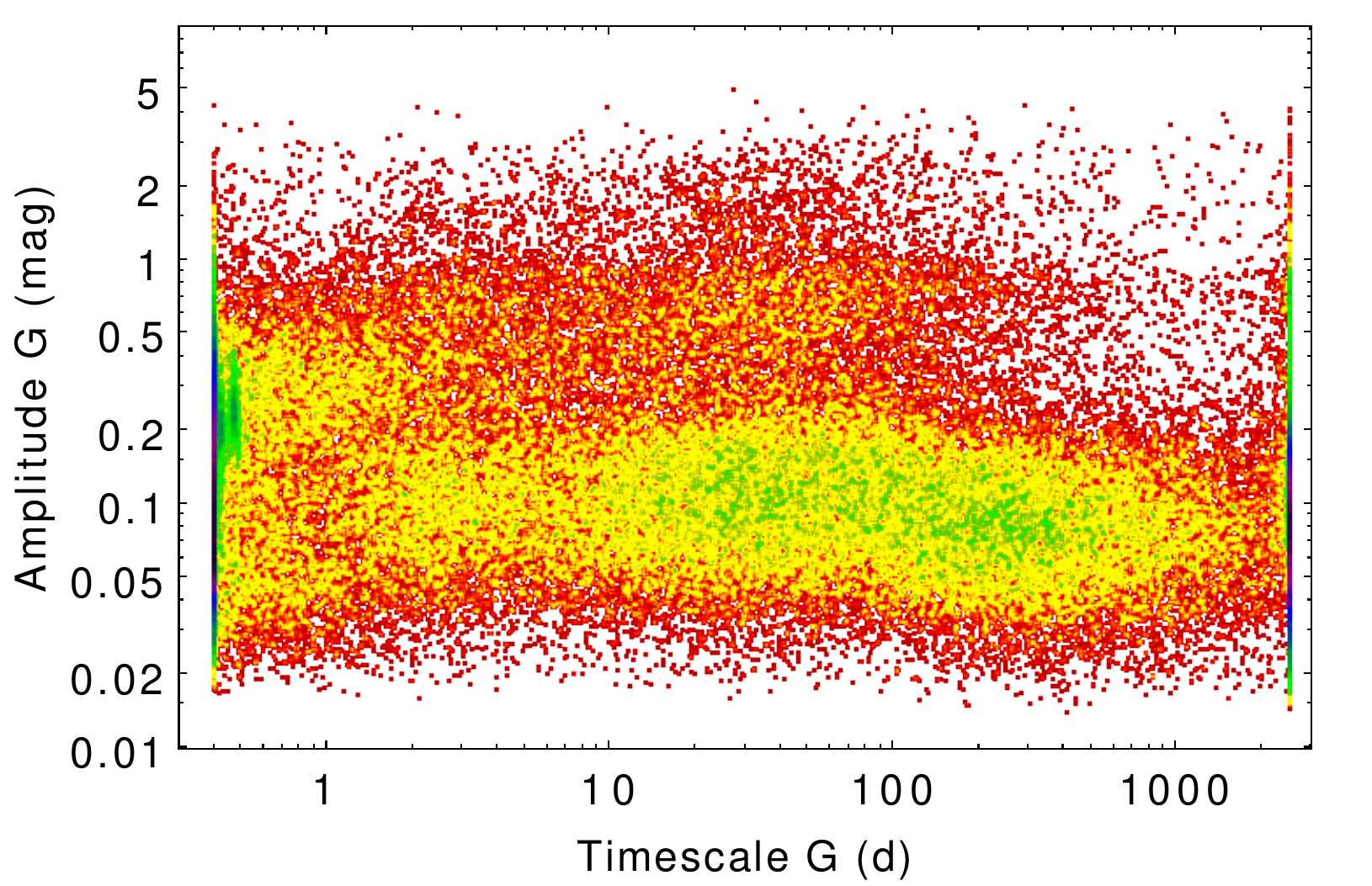}
    \caption{Amplitude vs timescale derived with both methods (GLS: top and SF: bottom) on a density log scale.}
      \label{fig:timescale_ampl}
\end{figure}

Figure~\ref{fig:timescale_ampl} shows the amplitude (as measured directly from the \gmag time series) versus the timescale obtained for sources with the adopted GLS method (top panel) and for those with the adopted SF method (bottom panel). The GLS method shows remaining artifacts due to the scanning law (see Sect.~\ref{ssec:quality_filters} and Fig.~\ref{fig:timescaleGLS}). It also shows aliasing for timescales beyond 500~d up to the maximum period used in the GLS algorithm (1000~d). The distribution of amplitudes appear bimodal: The majority of the amplitudes lies in the 0.05-0.5~mag range mainly reflecting variability in stochastic and quasi-periodic sources, with a few extremes up to several magnitudes mainly in bursters and aperiodic dippers. We recall that this amplitude is measured as the range (in absolute value) between the minimum and maximum magnitudes in the observed time series (i.e. it is not a product of the fitting). The SF timescales are also affected by artifacts, particularly close to the edges of the method, likely due to problems in the convergence of the fitting algorithm: only timescales in the range $\tau=0.55-2000$~d should be considered as realistic for this method (see Fig.~\ref{fig:timescale_ampl_zoom} for zooms near the edges of the SF timescales). We kept the entries nevertheless to ensure that we retained the variable YSO candidates as they could have interesting results with the colour-magnitude method; however, we did not `nullify' the fields due to the lack of available time before providing our final results further to DPAC.

The DR3 pilot study reports its regime fractions after rejecting unreliable SF fits, so a fair comparison requires an equivalent filter. Applying the same criterion, rejecting $\tau$ within 5\% of the fitting bounds, removes 38,897 sources, 37.3\% of all SF timescales, split between the lower bound (22,866) and the upper one (16,031). Adopting in addition the DR3 long-trend definition of half the light curve duration rather than our fixed 250~d, we find 67.8\% of timescales in the rotation regime and 25.0\% in the intermediate one, against 62\% and 24\% in the pilot study, respectively. The intermediate fractions are in agreement, while rotation timescales are  more frequent (by about 6 percentage points) in DR4, which we attribute to the longer baseline recovering periodic signals that DR3 could not detect. We do not, however reproduce the bimodal timescale distribution reported in the pilot study \citep{GDR3_Chloe}, suggesting that the peak found initially around 50-100~d was likely influenced by spurious signals introduced by the scanning law (see Fig-\ref{fig:timescaleGLS}). As Fig.~\ref{fig:timescale_dist} shows, the GLS timescales peak between 3 and 5~d and fall away above 20~d, while the SF timescales are close to flat across the whole range and their sum is a single broad distribution with no separate intermediate peak.

\begin{figure}[!t]
    \centering
    \includegraphics[width=\columnwidth]{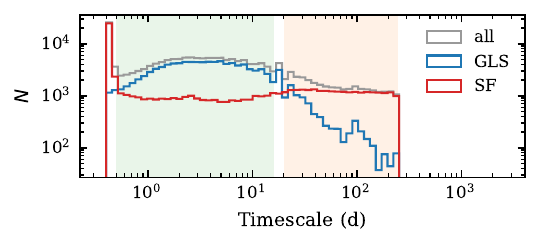}
    \caption{Distribution of timescales for non-\texttt{L} sources ($\tau <250$~d), split by method. Shaded regions mark the rotation ($0.5-16$~d) and intermediate ($20-250$~d) regimes of \citet{GDR3_Chloe}. The spike at 0.4~d is the lower bound of the SF fitting range.}
    \label{fig:timescale_dist}
\end{figure}

\begin{figure}[!t]
    \centering
    \includegraphics[width=\columnwidth]{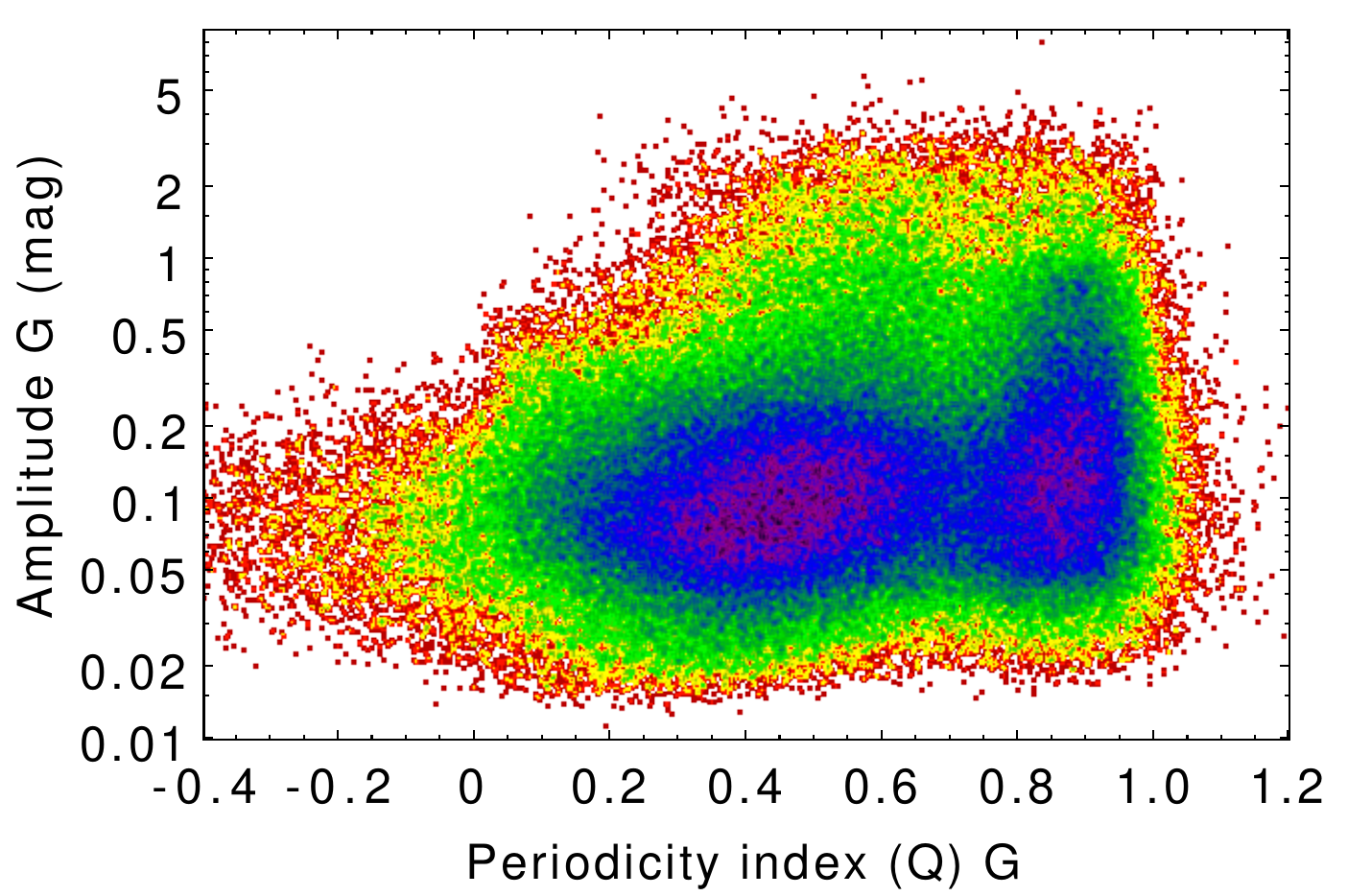}
    \includegraphics[width=\columnwidth]{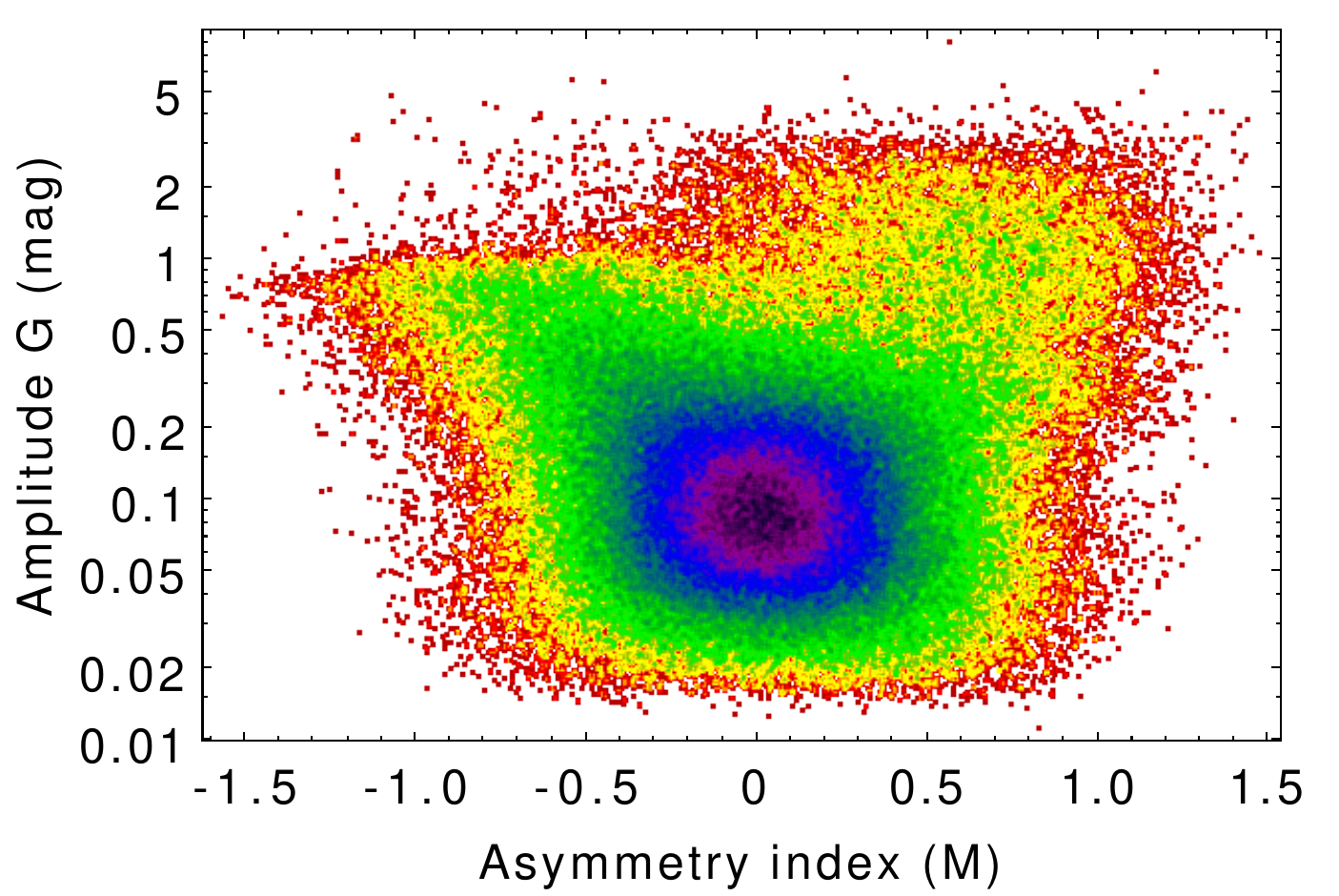}
    \caption{Amplitude vs periodicity (Q; top) and asymmetry (M; bottom) in a density log scale.}
    \label{fig:qm_ampl}
\end{figure}

Figure~\ref{fig:qm_ampl} shows the amplitudes versus the indices $Q$ and $M$. As expected, the amplitudes can reach larger values for aperiodic sources, while they tend to be smaller for more regular sources. Similarly, the amplitudes are larger for asymmetric sources. Interestingly, the amplitudes for negative $M$ values (i.e. bursts) tend to reach a plateau $0.7-1$~mag, while they show larger values up to $3-4$~mag for positive $M$ values (i.e. dips). We note that some of the reported amplitudes are contaminated by remaining outliers that were not caught by the pipeline operators; however, this is not likely to affect the overall distributions of amplitudes, suggesting that bursters in our sample show amplitudes up to 1~mag, while dippers show amplitudes from about 0.3~mag up to 4~mag. This is consistent with the overall picture in \citet{Fischer2023}, where the larger amplitudes are due to disk occultations.

\subsubsection{Colour-magnitude slope}
\label{sssec:res_slope}

Figure~\ref{fig:slope_correl} (top) shows the slope and correlations for the colour-magnitude analysis. Most sources have slopes in the \gmag vs \gmag-\grp plane that are close to zero, but with a poorer correlation and greater \grp variability than in \gmag (Fig.~\ref{fig:slope_flat}), while a significant fraction exhibit positive slopes and a greater correlation up to a value of 1.6 radians. Two loci can be observed with positive (up to 1.0) correlation coefficients between the \gmag band and the \gmag-\grp colour: the first between 1.1 and 1.6 allows us to employ the definition of sub-classes described in Sect.~\ref{sssec:slope_classes}. The second one also shows positive correlations between 0.7 and 0.9. 
This occurs when the \grp curve is flat: the \gmag and \gmag-\grp variables become identical, apart from an offset (the constant \grp value), and this diagonal distribution of points appears then at 45 deg (i.e. $\pi/4 = 0.78$ rad). Figure~\ref{fig:slope_correl} (bottom) shows the \gmag amplitude versus the slope instead, indicating that the two loci generally have a greater variability amplitude than sources with small slope and poor correlation (see also Sect.~\ref{sssec:res_timescales} for a discussion on amplitudes).

\begin{figure}
    \centering
    \includegraphics[width=\columnwidth]{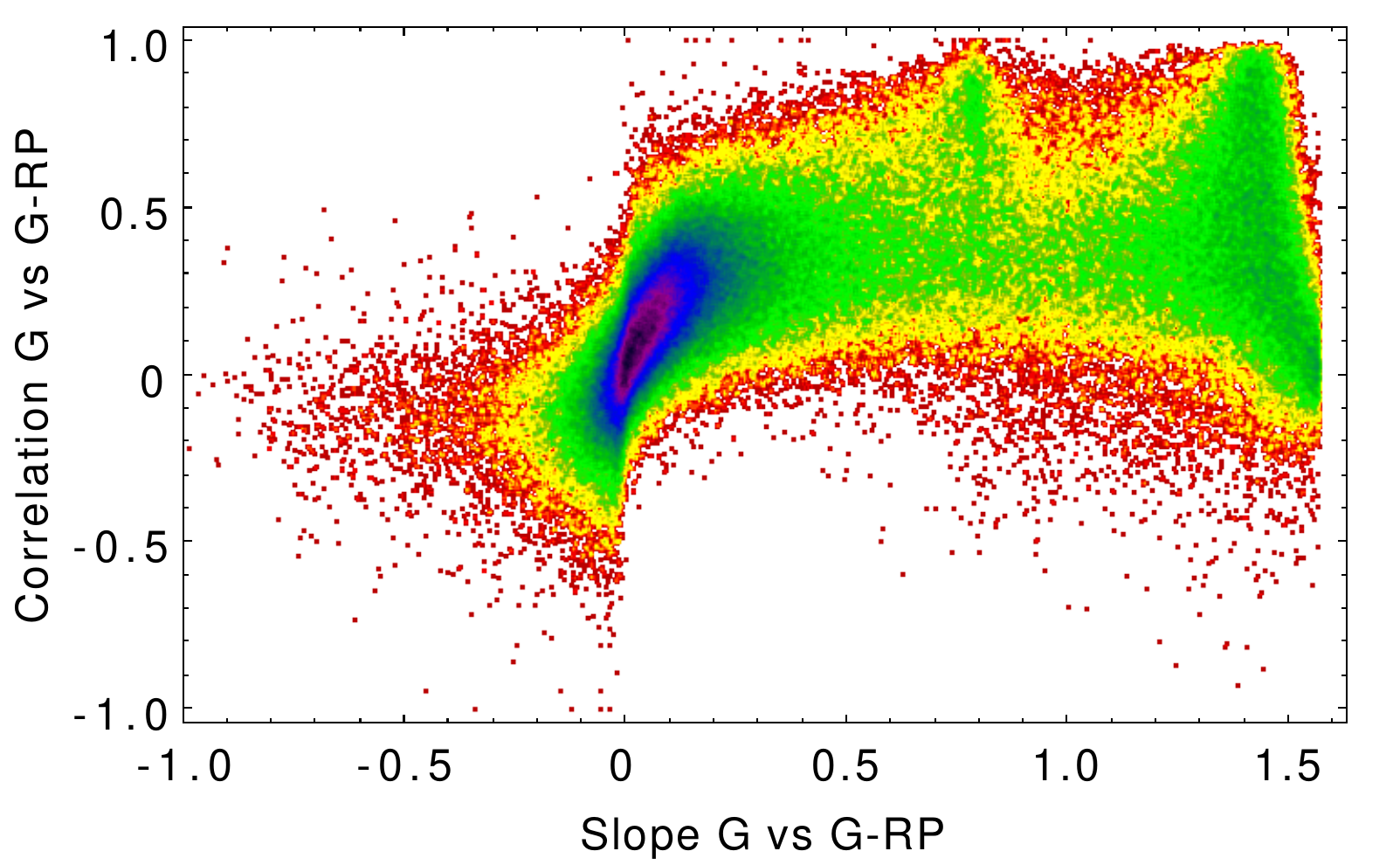}
    \includegraphics[width=\columnwidth]{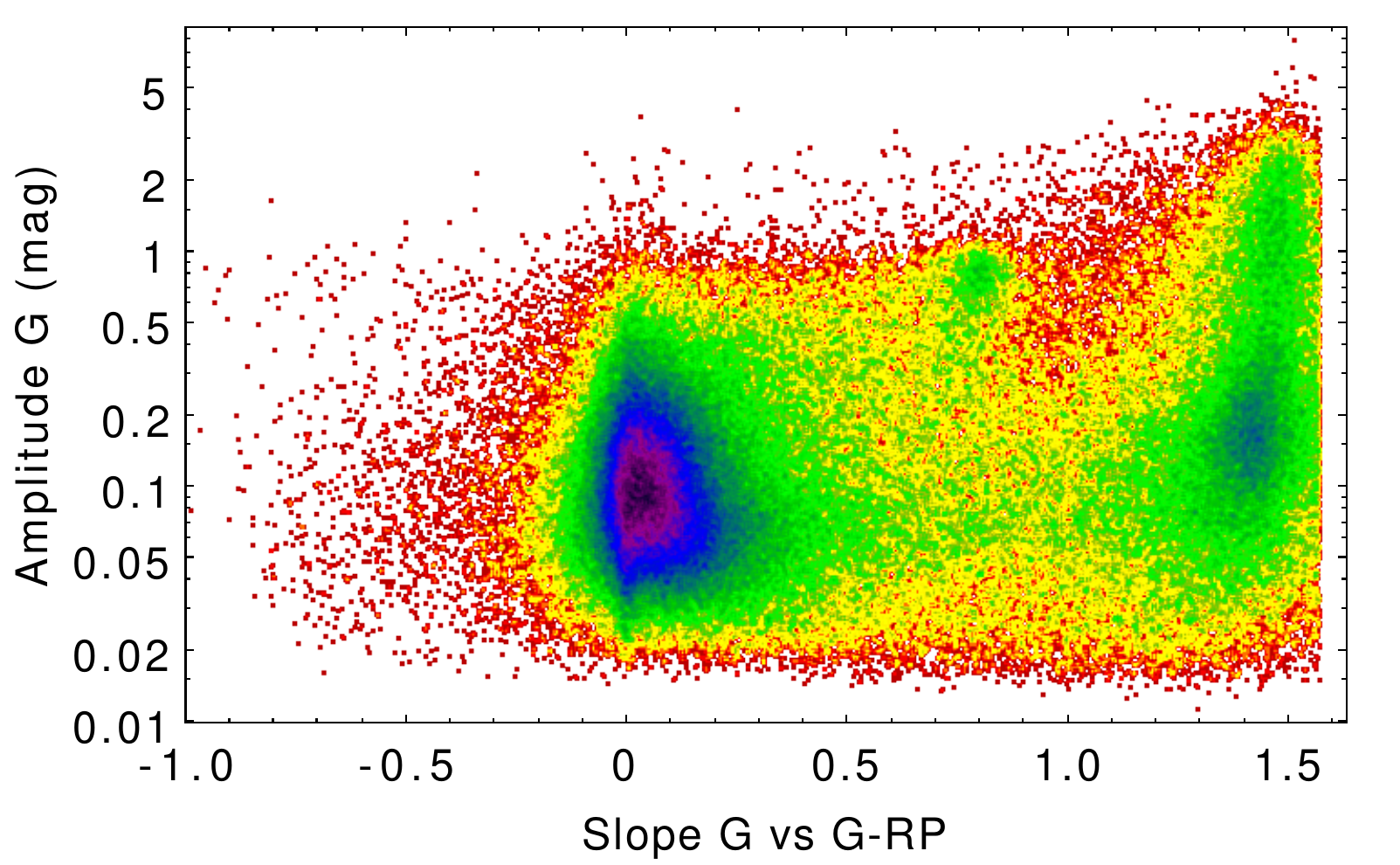}
    \caption{Top: Slope in the \gmag vs $\gmag-\grp$ plane against the correlation coefficient between the same (re-binned) time series in a density log scale. Bottom: Same against the \gmag variability amplitude.}
    \label{fig:slope_correl}
\end{figure}

A slope and its uncertainty are available for 218,045 sources, 99.9\% of the catalogue, but a colour label is assigned only to the 16,142 sources, 7.4\%, that satisfy the three reliability criteria of Sect.~\ref{sssec:slope_classes}. Table~\ref{tab:slope_freq} gives the frequency of each category. The intermediate class dominates with 52.9\% of the labelled sample, followed by colour-independent variables at 28.1\%, fluctuating accretion at 14.9\% and short brightening at 4.0\%. Figure~\ref{fig:slope_cat} shows an example source for each category.

\begin{table}[!th]
\caption{Colour-magnitude slope categories.}
\label{tab:slope_freq}
\centering
\begin{tabular}{llrr}
\hline\hline
Class & $\theta$ (rad) & $N$ & \% \\
\hline
\texttt{SB} & $1.10-1.30$ &   644 &   4.0 \\
\texttt{FA} & $1.30-1.38$ & 2,410 &  14.9 \\
\texttt{I}  & $1.38-1.48$ & 8,547 &  52.9 \\
\texttt{CI} & $\geq 1.48$ & 4,541 &  28.1 \\
\hline
Total & & 16,142 & 100.0 \\
\hline
\end{tabular}
\end{table}

\subsection{Overlaps and misclassification}
\label{ssec:overlap}

As mentioned in Sect.~\ref{ssec:quality_filters}, close to 200 sources were initially overlapping before being removed from the SOS YSO catalogue in \texttt{vari\_yso} because they were known not be YSO sources. 
Overlaps are still present in the different SOS tables, as indicated in the \texttt{vari\_summary} table. There are 12,972 overlaps in \texttt{vari\_short\_timescale} (\citealt{Roelens2018} and Eyer et al., in prep.),
40 in \texttt{vari\_eclipsing\_binary} (Holl et al., in prep.),
31,034 in \texttt{vari\_rotation\_modulation} and 699 in \texttt{vari\_flaring\_star} (\citealt{DR4-DPACP-305}), and 214 in \texttt{vari\_pms\_oscillator} (\citealt{DR4-DPACP-276}; their final catalog, with additional pulsating PMS candidates, includes a total overlap of 392 sources). Such overlaps are considered as acceptable as YSO can exhibit the variability pattern studied in the other SOS packages. Naturally, contamination may furthermore explain the presence in another table (e.g. a YSO candidate may actually be a main sequence star studied in the rotation modulation package). We also note that misclassification by the different classifiers may also lead to the presence of YSOs in other SOS tables and their absence in the YSO table. In particular, the long period variable table \citep{DR4-DPACP-254} contains several known YSOs, in particular embedded FU Ori-type stars (e.g. Gaia DR4 = 3101809648715338752 = Gaia DR3 3101809648711790080 = V960 Mon, a YSO with decaying light curve after an outburst; see \citealt{Carvalho2023}, or Gaia DR4 3016106909210376704=V883 Ori: they were classified as \texttt{LPV}, and, thus, were processed by the linked SOS package).

Known YSOs can also be present in the \texttt{vari\_classifier\_result} table, with no \texttt{classifier\_best\_class\_name}, but they are not found elsewhere in any SOS table. For instance, there is Gaia 18dvy = Gaia DR4 2059895933266183936, which had a low \texttt{prob\_yso} in \texttt{OvrCv} and only 0.79 in \texttt{Ovr} (and, thus, with no best class name assigned) as well as the prototype star FU Ori = Gaia DR4 3336092864798790144, which had  \texttt{prob\_yso=0.95} for the \texttt{Ovr} classifier, but only 0.74 for the \texttt{OvrCv}, which explains that it did not enter the SOS YSO package or did not have an assigned \texttt{classifier\_best\_class\_name}. A similar case is represented by V346 Nor = Gaia DR4 5943849809885902720, which had low YSO probability with \texttt{Ovr}, probably due to the low number of data points (see \citealt{DR4-DPACP-258} for details). DR4 users should, thus, expect some contamination but also missing sources in \texttt{vari\_yso} and the classification results.

\section{Discussion}

\subsection{Reliability of the periodicity index}
\label{ssec:q_reliability}

As seen in Fig.~\ref{fig:qm}, the distribution of $Q$ extends below zero and above unity, which is unexpected (though understandable from a statistical perspective, since the relevant quantities are estimates with associated uncertainties) under the interpretation of $Q$ as a fraction of unexplained variance. A total of 4390 sources (2.4\% of those with $Q$ index) have $Q<0$, and 1655 have $Q>1$. These values turn out to be the visible extreme of a limitation that affects a larger fraction of the catalogue and which follows from the definition of $Q$. Since the pipeline code was frozen before the final production run required by DPAC and the schedule did not allow for re-processing, below we present the mechanism, its extent, and a diagnostic that users can apply themselves.

\subsubsection{Origin of unexpected $Q$ values}
\label{sssec:q_negative}

From Eq.~\ref{eq:qindex}, $Q$ is the ratio of $\sigma_r^2 - \langle\sigma\rangle^2$ to $\sigma_m^2 - \langle\sigma\rangle^2$, where $\langle\sigma\rangle^2$ represents the photometric noise floor. A negative value therefore requires the two differences to have opposite signs, which can arise either when the residual variance falls below the noise floor, while the total variance remains above it, or the reverse. Decomposing $Q$ into its terms shows that all 4390 sources belong to the first case and none to the second. We note that there are no cases where both the numerator and denominator were negative.

The magnitude of a negative $Q$ is set by the denominator. As the light curve variance approaches the noise floor, $\sigma_m^2 - \langle\sigma\rangle^2$ tends to zero and $Q$ diverges, while the numerator stays small and negative. This suggests using the ratio of the light curve variance to the noise floor as an indicator of how well determined $Q$ is. We initially adopted $\sigma_m^2 / \langle \sigma \rangle^2$, which comes exactly from the denominator of Eq.~\ref{eq:qindex}, but the mean of the errors is not published in the archive. We therefore approximate it by
\begin{equation}
     R = \frac{\sigma_m^2}{\langle \sigma^2 \rangle} = \left( \texttt{std\_dev\_over\_rms\_err\_mag\_g\_fov} \right)^2,
    \label{eq:reliability}
\end{equation}
which normalises by the mean of the squared uncertainties rather than the square of the mean. Although this is not the same quantity, it is smaller by only about 6\% on average in our sample; furthermore, \texttt{std\_dev\_over\_rms\_err\_mag\_g\_fov} is publicly available in the \texttt{vari\_summary} table. We note that the \gmag uncertainties in the RFOV time series are not statistical errors but the standard deviation of the employed individual astrometric field (i.e. CCD, measurements). Here, $R$ measures how far the observed variance exceeds the scatter expected from these uncertainties alone. Values close to unity indicate a source barely variable above its own measurement errors, for which the phase-folded light curve is dominated by noise and no reliable waveform can be estimated. Sources with $Q<0$ have a median $R$ of 1.65, against 4.66 for all sources with a $Q$ index. 

Figure~\ref{fig:negq_examples} contrasts two sources that both have $Q<0$ but differ by an order of magnitude in $R$. The source in the left column has $R=1.02$ and shows no coherent phase-folded structure, yet the Savitzky-Golay filter traces a path through the scatter and leaves residuals just below the mean uncertainty, giving $Q=-1.334$. The source in the right column has $R=14.72$ and an unambiguous periodic signal, but its $Q=-0.025$ is also formally negative. It is neither $Q$ nor the amplitude separating them, whereas $R$ identifies the second as reliable.

\subsubsection{Extent of the effect}
\label{sssec:q_marginal}

We adopted $R<2$ as our definition of a marginally variable source, above which we consider the waveform estimate and hence $Q$ to be more reliable. The choice is empirical, since the quality of the light curves degrades gradually with decreasing $R$ rather than at any sharp break, as we confirmed by visual inspection across the whole range. A threshold of 2 sits above the median $R$ of 1.65 found for the $Q<0$ sources discussed above, while still retaining most of the catalogue. On this criterion 34,896 sources, 19.1\% of those with a $Q$ index, are marginal. The upper panel of Fig.~\ref{fig:q_reliability} shows the relation between $R$ and $Q$, with the distribution diverging towards both extremes of $Q$ as $R$ approaches unity. The lower panel gives the marginal fraction as a function of $Q$, which reaches a minimum of 8.4\% near $Q\approx0.45$, rising to 100\% at $Q\approx-0.5$ and to 54\% at the upper end of the $Q$ range. Between the class boundaries at $Q=0.11$ and $Q=0.61$ the curve is U-shaped. Both tails are therefore affected.

The sign of $Q$ does not mark a boundary in reliability. The marginal fraction varies smoothly from 59.1\% in $-0.05\leq Q<0$ to 41.8\% in $0\leq Q < 0.05$ and 26.6\% in $0.05 \leq Q < 0.10$. Sources just above zero are published with a morphological class while those just below receive none, although the two groups are comparable in reliability.

The lower panel of Fig.~\ref{fig:reliability_drivers} shows the distribution of $R$ per class. The asymmetric classes are the most robust, with marginal fractions of 6.0\% (\texttt{QPD}), 10.5\% (B), 12.0\% (\texttt{APD}), and 18.8\% (\texttt{EB}), while the symmetric classes \texttt{P} and \texttt{S} reach 33.8\% and 33.7\%. Since \texttt{P} and \texttt{S} are defined by $|M| \leq 0.25$ and photometric noise is symmetric, noise-dominated sources are preferentially assigned to them. In particular, \texttt{EB} shares the periodicity requirement of \texttt{P}, but demands an asymmetry that noise does not produce and is correspondingly more reliable.

\begin{figure}[!t]
    \centering
    \includegraphics[width=\columnwidth]{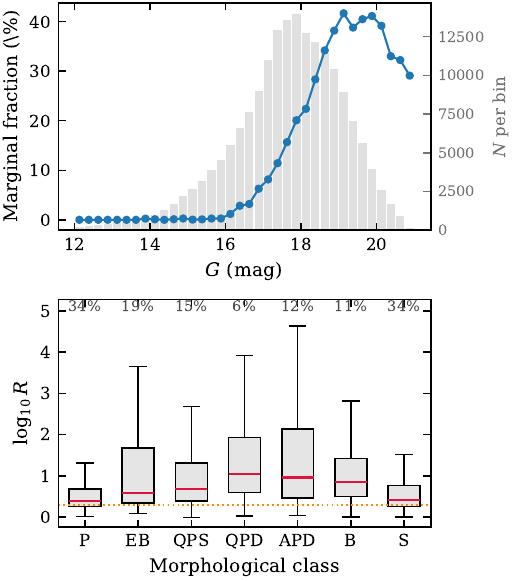}
    \caption{Dependence of the marginal fraction on magnitude and morphological class. Top: Fraction of marginal sources, defined as $R<2$, against $G$, with the histogram showing the number of sources per bin on the right axis. Bottom: Distribution of $\log_{10}R$ for each morphological class, with the dotted line at $R=2$ and the percentage of marginal sources given above each box.}
    \label{fig:reliability_drivers}
\end{figure}

\subsubsection{Photometric noise as the driver}
\label{sssec:q_driver}

The upper panel of Fig.~\ref{fig:reliability_drivers} shows that the marginal fraction is governed by apparent magnitude. Essentially no source brighter than $G=16$ is marginal, and above this the fraction rises steeply, reaching 14.2\% at $17<G<18$, 30.4\% at $18<G<19$ and 40.5\% at $19<G<20$. The decline beyond $G=20$ is a selection effect, since only large-amplitude variables are detected at the faint limit. Marginal sources have a median $G$ of 18.68 against 17.5 for the remainder and are redder, with median $\gbp-\grp$ of 3.16 against 2.84.

We find that neither the number of epochs nor the phase coverage show any dependence on $Q$ or on $R$, so neither one is assumed to contribute to this effect. This is worth noting because \citet{GDR3_Chloe} identified incomplete phase coverage as a source of over-fitted waveform in DR3, a concern less prominent with the longer DR4 baseline.

The two timescale methods behave differently, with a median $R$ of 7.42 and a marginal fraction of 9.5\% for GLS timescales against 2.74 and 32.5\% for SF timescales. The GLS requires a significant periodogram peak whereas the SF fit is accepted whenever its parameters are finite and within bounds, which also explains the elevated marginal fractions of the predominantly SF-derived \texttt{S} and \texttt{APD} classes.

\subsubsection{A diagnostic for catalogue users}
\label{sssec:q_diagnostic}

We suggest a threshold of $R<2$, below which the $Q$ index and the associated morphological class should be treated with caution. Applying this cut retains 147,737 sources, which is 80.9\% of those with a $Q$ index and still more than six times the 23,213 sources for which the DR3 pilot study derived $Q$ index \citep{GDR3_Chloe}. Among sources with an assigned morphological class, the composition shifts accordingly, with the \texttt{S} fraction falling from 19.4\% to 15.9\% and \texttt{QPD} rising from 11.1\% to 12.9\% (see Table~\ref{tab:class_freq}). The appropriate threshold depends on the application, and users can balance completeness with reliability.

We note that this limitation is not specific to our implementation. It follows from the definition of $Q$ as a ratio of variances measured against photometric noise, so it arises whenever the method is applied to sources whose variability is comparable to their measurement uncertainties.

The colour-magnitude slope analysis is unaffected. The reliability criteria required for a colour label (Sect.~\ref{sssec:slope_classes}) implicitly exclude noise-dominated sources and the 15,179 sources with a colour label have a median $R$ of 448 (with none of them being marginal).

\subsection{Comparison between two pipeline approaches}
\label{ssec:comparison}
\begin{figure}[!t]
    \centering
    \includegraphics[width=\columnwidth]{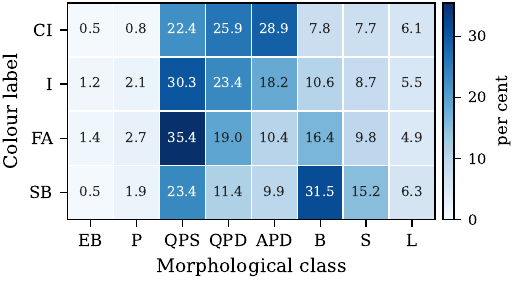}
    \caption{Comparison between the colour label and $Q/M$ categories. Summing along x axis gives 100\%.}
    \label{fig:slope_qm_comp_pct}
\end{figure}

Figure~\ref{fig:slope_qm_comp_pct} shows a comparison of the labels derived from each method. Although each method has its own limitations (e.g. the derivation of a timescale for the $Q/M$ method and outliers in the colour-magnitude slope determination), we can expect that some labels overlap because they are tracing the same physical processes occurring during the observed time series. In particular, accretion bursts should be most frequent in both the $Q/M$ \texttt{B} class and in the colour-magnitude \texttt{SB}, and indeed the percentage for $Q/M$ bursters is highest in the \texttt{SB} label, followed by the \texttt{QPS}. The latter is most found in \texttt{FA} and in \texttt{I}, indicating that as the morphological class indicates a quasi-periodic behaviour, accretion still plays a significant role in the shape of time series. The \texttt{CI} label is dominated by aperiodic dippers, followed by quasi-periodic dippers, although the quasi-periodic sources are still high, highlighting the difficulty to disentangle the variability mechanism. Overall, the two approaches seem to identify similar processes but they are, in fact, simple complementary attempts to identify the variability mechanism in YSOs.

\subsection{2MASS and unWISE cross-match\label{sect:ir_xmatch}}
{To extend the \textit{Gaia}-based characterisation of the candidate young stellar objects into the infrared, we cross-matched the \textit{Gaia} catalogue with the Two Micron All Sky Survey \citep[2MASS;][]{2006AJ....131.1163S} and the unWISE \citep{2019ApJS..240...30S} catalogue. The 2MASS measurements provide photometry in the $J$, $H$, and $K_s$ bands at approximately 1.25, 1.65, and 2.16~$\mu$m, while unWISE provides the longer-wavelength $W1$ and $W2$ measurements at approximately 3.4 and 4.6~$\mu$m. This wavelength coverage is important because YSOs are frequently affected by substantial extinction and may possess circumstellar disks or envelopes that produce excess infrared emission. Infrared colours therefore provide information that cannot be obtained from the optical \textit{Gaia} data alone and are useful for identifying embedded sources, characterizing disk emission, and distinguishing YSO candidates from reddened field stars and other contaminants.}

{A uniform 2$^{\prime\prime}$ matching radius was used for all catalogues. While the angular resolution of \textit{Gaia} is much better, and that of the infrared cameras is slightly worse, we decided to use this value to avoid source confusion that is likely present in star-forming regions. Analysis of the angular separation distributions with both 2MASS and unWISE showed that the peak is even below 0.2$^{\prime\prime}$. A 2MASS counterpart to the \textit{Gaia} 218,341 sources is available for 209,437 sources (95.92\%), whereas an unWISE counterpart is available for 203,200 sources (93.07\%). After requiring a valid positive flux, the resulting magnitude measurements are available for 209,437 sources in each of the three 2MASS bands, 202,052 sources in $W1$, and 199,248 sources in $W2$. The unWISE fluxes were converted to Vega-system magnitudes using a zero point of 22.5, and catalogue fluxes in nanomaggies, when available and at positive values.
}

{Table~\ref{tab:ir_magnitude_statistics} summarises the apparent-magnitude distributions (Fig.~\ref{fig:irbrightness}). The median magnitudes become progressively brighter from the optical to the mid-infrared: the median \textit{Gaia} magnitude is $G=17.78$, compared with $W2=12.87$. For the subset with measurements in all six bands, the median colours are $G-W2=4.74$, $J-W2=1.32$, $K_s-W2=0.32$, and $W1-W2=0.13$ mag. The large optical-to-infrared colour is consistent with strong extinction in the \textit{Gaia} band (see Fig.~\ref{fig:ap_ext_sky} for the Galactic sky distribution for $A_G$ and Fig.~\ref{fig:ap_ext} for the distribution of the \gmag extinction and excess colour E(\gbp-\grp)), while the near- and mid-infrared colours reflect a combination of reddening, stellar photospheric emission, and excess emission from circumstellar dust. The relatively small median $W1-W2$ colour indicates that the sample as a whole is not uniformly dominated by strongly embedded objects, although the broad distributions and red tails show that a subset has substantial infrared excess.}

\subsection{Evolutionary status\label{sect:evolstatus}}
To obtain an estimate about the evolutionary status of our sources we first examined the observed (not de-reddened) $H-K_s$ versus $W1-W2$ plane using the colour boundaries of \citet{KoenigLeisawitz2014} (Fig.~\ref{fig:ir_appendix_d4}, upper panel). For the quality-selected sample, we required $W1\leq13$ mag and applied their Eqs.~(21)--(25) to identify the Class~II and Class~I colour regions. Of the 79\,291 sources meeting the magnitude cut, 9\,166 (11.56\%) lie in the Class~II region and 367 (0.46\%) in the Class~I region, giving a combined occupancy of 12.02\%. The combined fraction is highest for the APD variability class (2\,618/7\,481; 35.00\%). These are occupancies of the published colour regions rather than classifications from the full \citet{KoenigLeisawitz2014} procedure: our catalogue contains unWISE $W1/W2$ photometry, but no $W3$ measurements with which to apply their preceding selection and rejection steps.

As a complementary description of the short-wavelength infrared spectral energy distribution, we calculated $\alpha_{\rm IR}=\mathrm{d}\log(\lambda F_\lambda)/\mathrm{d}\log\lambda$ from an unweighted linear fit to the three $K_s$, $W1$, and $W2$ measurements (Fig.~\ref{fig:ir_appendix_d4}, lower panel). Using the conventional boundaries $\alpha_{\rm IR}=-1.6,-0.3,$ and $+0.3$ \citep{Greene1994,Evans2009}, 126 (0.09\%), 435 (0.30\%), 8\,747 (5.93\%), and 138\,128 (93.69\%) of the 147\,436 quality-selected sources fall in the Class~I-like, flat-spectrum-like, Class~II-like, and Class~III-like slope intervals, respectively. Following the additional $\alpha_{\rm IR}=-2.5$ division used by \citet{Grossschedl2019}, the Class~III-like interval contains 95\,194 (64.57\% of the full sample) sources with $-2.5<\alpha_{\rm IR}\leq-1.6$ (thin-disc-like slopes) and 42\,934 (29.12\%) with $\alpha_{\rm IR}\leq-2.5$ (photosphere-like slopes). The $-2.5$ boundary was motivated by longer-wavelength, extinction-corrected data, whereas our slope covers only uncorrected 2.16--4.60\,$\mu$m. These intervals should therefore not be interpreted as evolutionary-class or disc fractions.

\section{Conclusions}

The \textit{Gaia} DR4 processing of variable sources (Eyer et al., in prep.)
has introduced a new SOS work package on the characterisation of the \gmag light curves of YSOs identified by supervised classification. Following filtering quality cuts, the final table \texttt{vari\_yso} contains 218,341 YSO candidate sources. 

The pipeline follows two different analysis paths: the first is based on the periodicity-asymmetry analysis introduced by \citet{Cody_2014}, refined for \textit{Gaia} by \citet{GDR3_Chloe} for DR3 and further adapted for DR4. This path allows the determination of morphological classes and timescales associated with the time series (either via a period search in a GLS periodogram or via a structure function). In DR4, only the analysis of the \gmag light curve was published. The analysis reveals several types of morphological classes, dominated by quasi-periodic sources, and including classical YSO variability types such as dippers, bursts, and so on. Long-term variability ($\tau > 250$~d) was also identified.

The second path involves the study of correlations between \gmag and the colour index \gmag-\grp in the DR4 time series. A slope is determined in the source CMD and associated with a classification label based on empirical thresholds. Such labels relate to extinction or accretion variability in the DR4 time series. The DR4 YSO sample appears to show a mixture between the two for most cases, while colour-invariant variability and then accretion fluctuation follows.

The new YSO pipeline offers the opportunity to characterise the \gmag time series of classified time series. While the pipeline still indicates that issues in parameters persist (e.g. spurious periods introduced in the GLS method due to the \textit{Gaia} scanning law or convergence issues at the edges of the SF ranges or simply difficulty to identify automatically a timescale in the time series), efforts were made to provide timescales, amplitude, and morphological and slope-magnitude classes to better understand the type of variability of the candidate YSO sources. We hope that the provided information will be useful to the community at large, together with the full sample of classified YSOs for cross-matches with, for instance, previously identified YSO candidates using astrometric and kinematic studies (pre-DR4 but also new ones) or to study variability as a function of age. For DR5, for which the time span covered by the time series will double, we aim to refine the pipeline by introducing a similar $Q/M$ approach for the spectro-photometric data in \gbp and \grp, and to use the epoch XP spectra (and potentially $G_{\rm RVS}$ for the brightest sources), particularly around the H$\alpha$ line (Ca triplet for $G_{\rm RVS}$), a tracer of accretion in young stars.

\begin{acknowledgements}
We thank the anonymous referee for providing useful comments that helped improve this publication. This  work  has  made  use  of  data  from  the  European  Space  Agency  (ESA)  mission
Gaia, 
processed by the Gaia Data Processing and Analysis Consortium (DPAC
consortium). Funding for the DPAC has been provided by national institutions, in particular the institutions participating in the Gaia Multilateral Agreement. See \url{https://gea.esac.esa.int/archive/documentation/GDR4/Miscellaneous/sec_acknowl/ for full acknowledgement}. 

We acknowledge the use of \topcat (Tool for OPerations on Catalogues And Tables; \citealt{topcat2005}) and of the SIMBAD database, operated at CDS, Stras-
bourg, France \citep{Wenger2000}.

M.A. acknowledges support by the Swiss National Science Foundation, grant 2000-1-240076.

M.M. and G.M. acknowledge support from the ESA PRODEX contract nr. 4000132054.

This work was also supported by the NKFIH NKKP grant ADVANCED 149943. Project no.149943 has been implemented with the support provided by the Ministry of Culture and Innovation of Hungary from the National Research, Development and Innovation Fund, financed under the NKKP ADVANCED funding scheme. This work received funding from the Hungarian NKFIH OTKA project no.~K-147380.

\end{acknowledgements}

%

\bibliographystyle{aa}

\bibliography{final}

\begin{appendix}

\onecolumn
\section{Example light curves}
\label{app:examples}

This appendix provides example light curves illustrating the two classification schemes. Figure~\ref{fig:class_examples} shows one source per morphological variability class (Sect.~\ref{sssec:morphology}), and Fig.~\ref{fig:slope_cat} one source per colour-magnitude slope category (Sect.~\ref{sssec:slope_classes}).

\begin{figure*}[!h]
    \centering
    \includegraphics[width=0.89\textwidth]{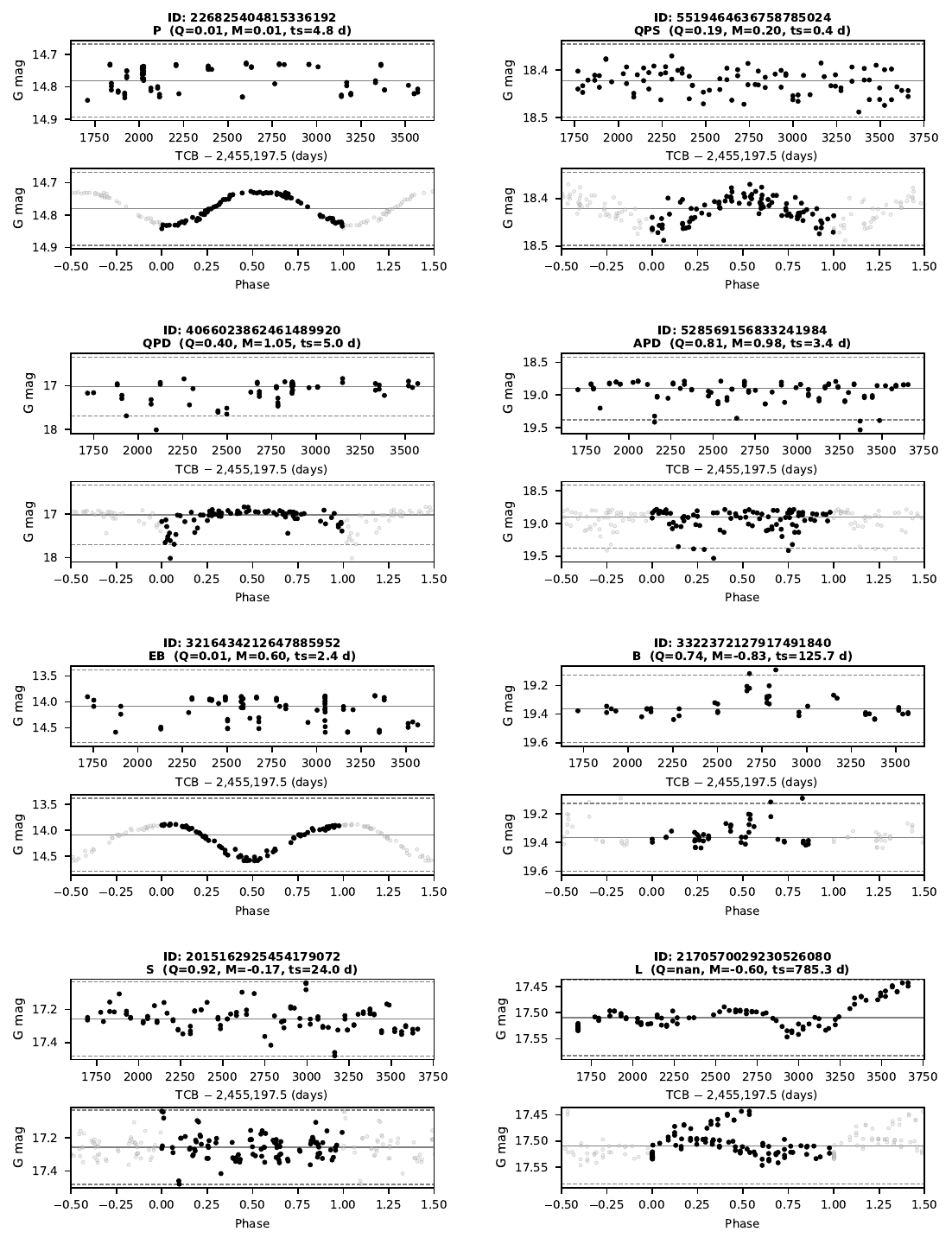}
    \caption{Example \gmag-band light curves for each morphological variability class. For each source, the top panel shows the full light curve and the bottom panel shows the phase-folded curve at the adopted timescale. Grey horizontal lines indicate the median (solid) and $\pm 3\sigma$ (dashed). Extended phase copies ($-0.5$ to $0$ and $1$ to $1.5$) are shown in light grey.}
    \label{fig:class_examples}
\end{figure*}

\begin{figure*}[!h]
    \centering
    \includegraphics[width=0.8\textwidth]{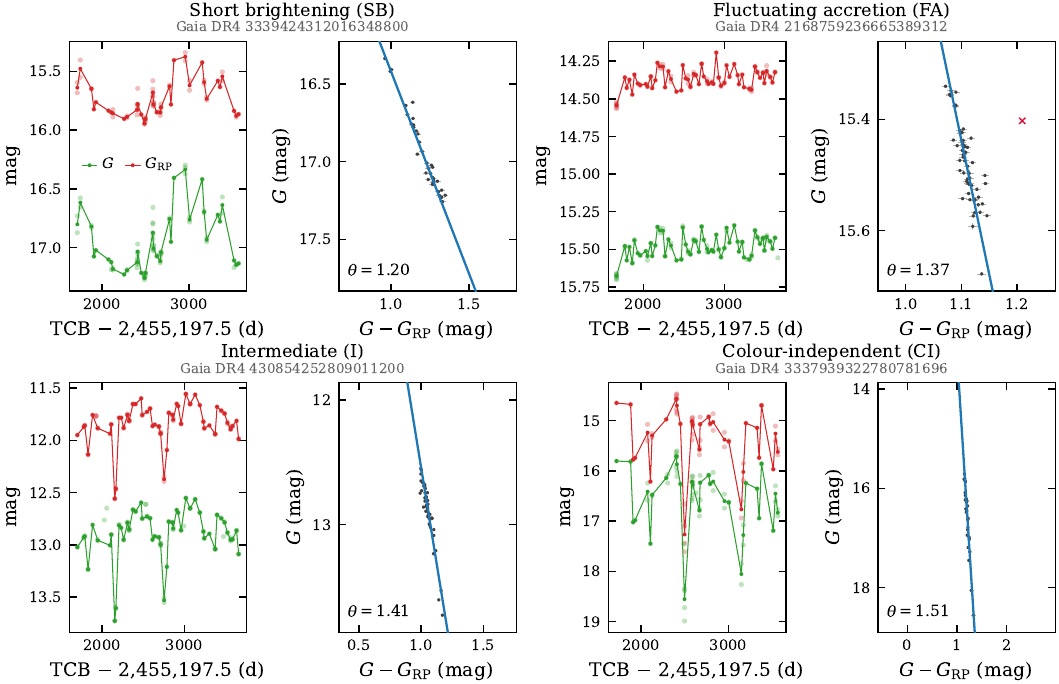}
    \caption{Example sources for each colour-magnitude slope category, arranged in blocks of two. Within each block the left panel shows the \gmag\ (green) and \grp\ (red) light curves, with the faint points giving the unbinned photometry and the connected points the binned time series. The right panel shows the corresponding CMD with error bars, the fitted line in blue, and the fitted angle $\theta$. Points rejected by the Mahalanobis-distance criterion are marked as 'x'.}
    \label{fig:slope_cat}
\end{figure*}

\begin{figure*}[!h]
    \centering
    \includegraphics[width=0.8\textwidth]{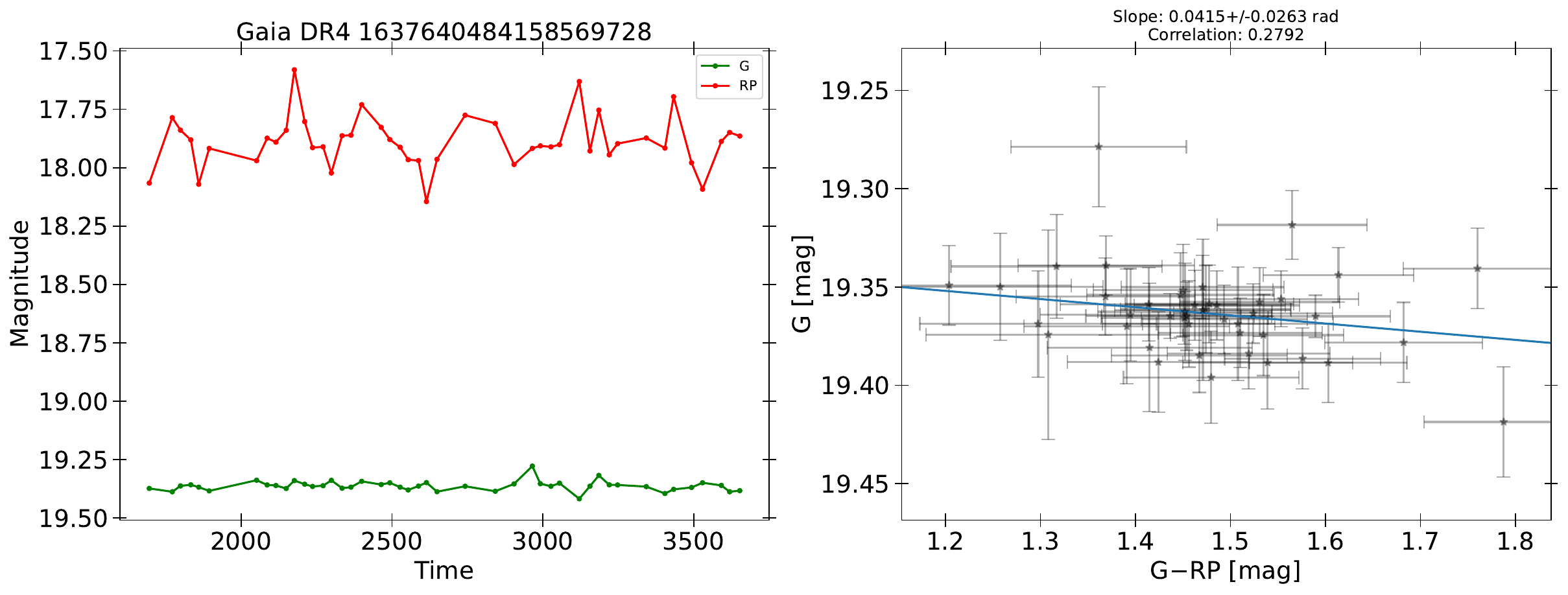}
    \includegraphics[width=0.8\textwidth]{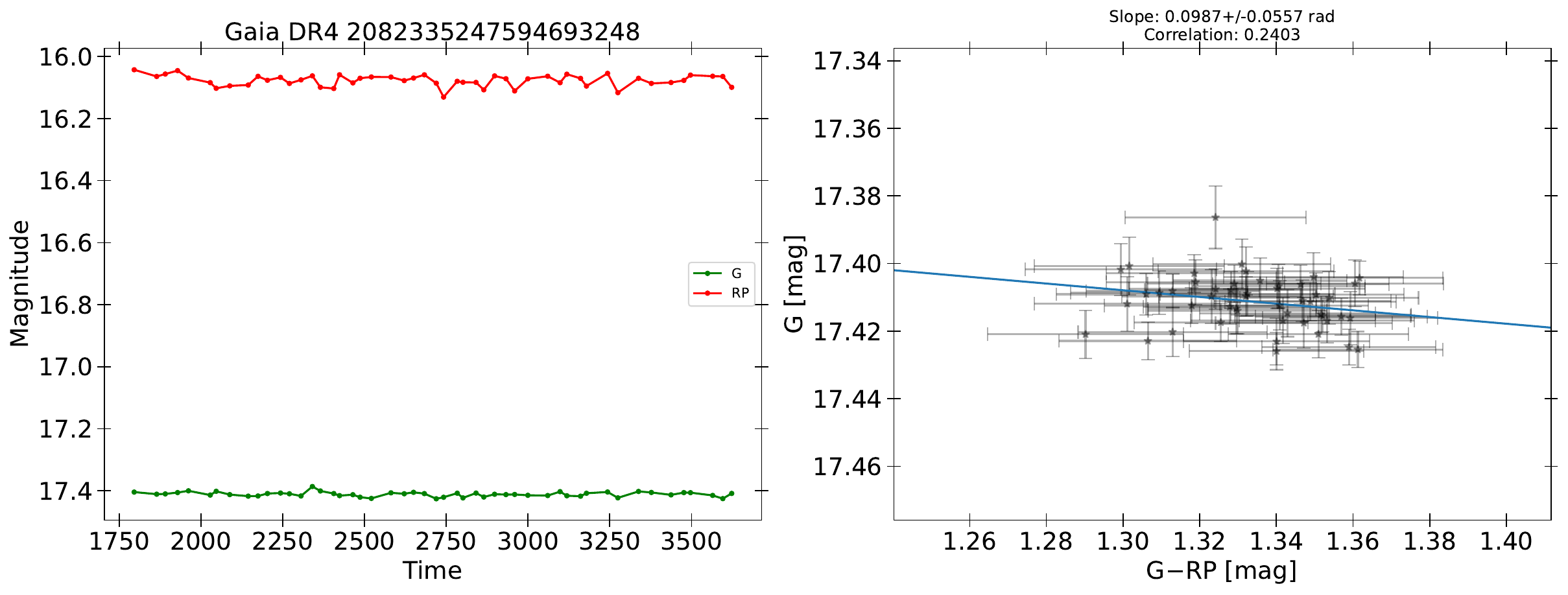}
    \caption{Example sources with slopes close to zero. The conventions are the same as in Fig.~\ref{fig:slope_cat}.\label{fig:slope_flat}}
\end{figure*}

\FloatBarrier
\section{Sources with out-of-range periodicity indices}
\label{app:negq}

Figure~\ref{fig:negq_examples} illustrates the mechanism producing out-of-range periodicity indices, as discussed in Sect.~\ref{ssec:q_reliability}, by contrasting two sources that are both characterised by $Q<0$ , but differ by an order of magnitude in the reliability parameter, $R$.

\begin{figure*}[!h]
    \centering
    \includegraphics[width=0.8\textwidth]{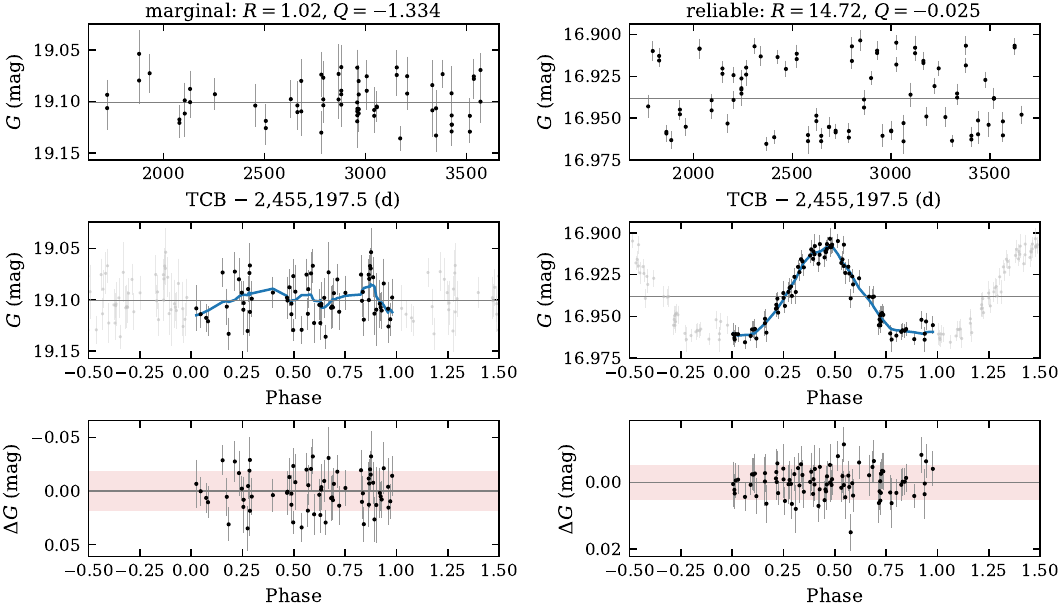}
    \caption{Two sources with $Q<0$, but contrasting reliability. Left: Gaia DR4 4273264929333305600, with $R=1.02$. Right: Gaia DR4 5327268118731770368, with $R=14.72$. Top: \gmag-band light curves. Middle: light curves phase-folded to the adopted timescale, with the Savitzky-Golay waveform in blue and repeated phase cycles in grey. Bottom: residuals after subtracting the waveform, with the shaded band marking $\pm \langle \sigma^2 \rangle$. Horizontal grey lines indicate the median magnitude.}
    \label{fig:negq_examples}
\end{figure*}

\FloatBarrier
\twocolumn
\section{Issues with the output parameters}
\label{app:issues}

We provide in this appendix additional figures related to known issues with the SOS YSO parameters in the \texttt{vari\_yso} table. 

\begin{figure}[!h]
    \centering
    \includegraphics[width=\columnwidth]{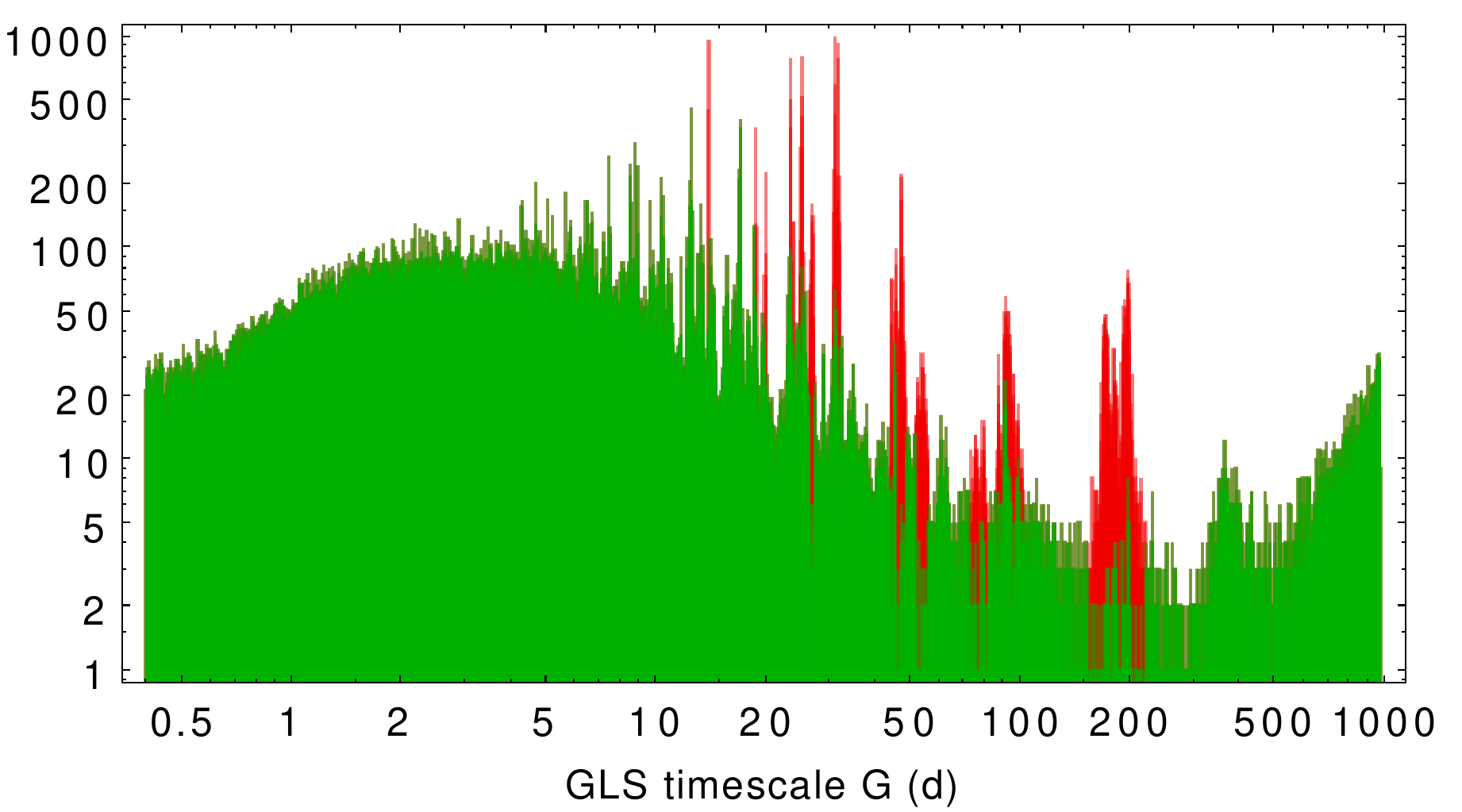}
    \caption{GLS timescales before (red) and after (green) the ecliptic-latitude-dependent frequency cuts described in Sect.~\ref{ssec:quality_filters}.}
    \label{fig:timescaleGLS}
\end{figure}

\begin{figure}[!h]
    \centering
    \includegraphics[width=\columnwidth]{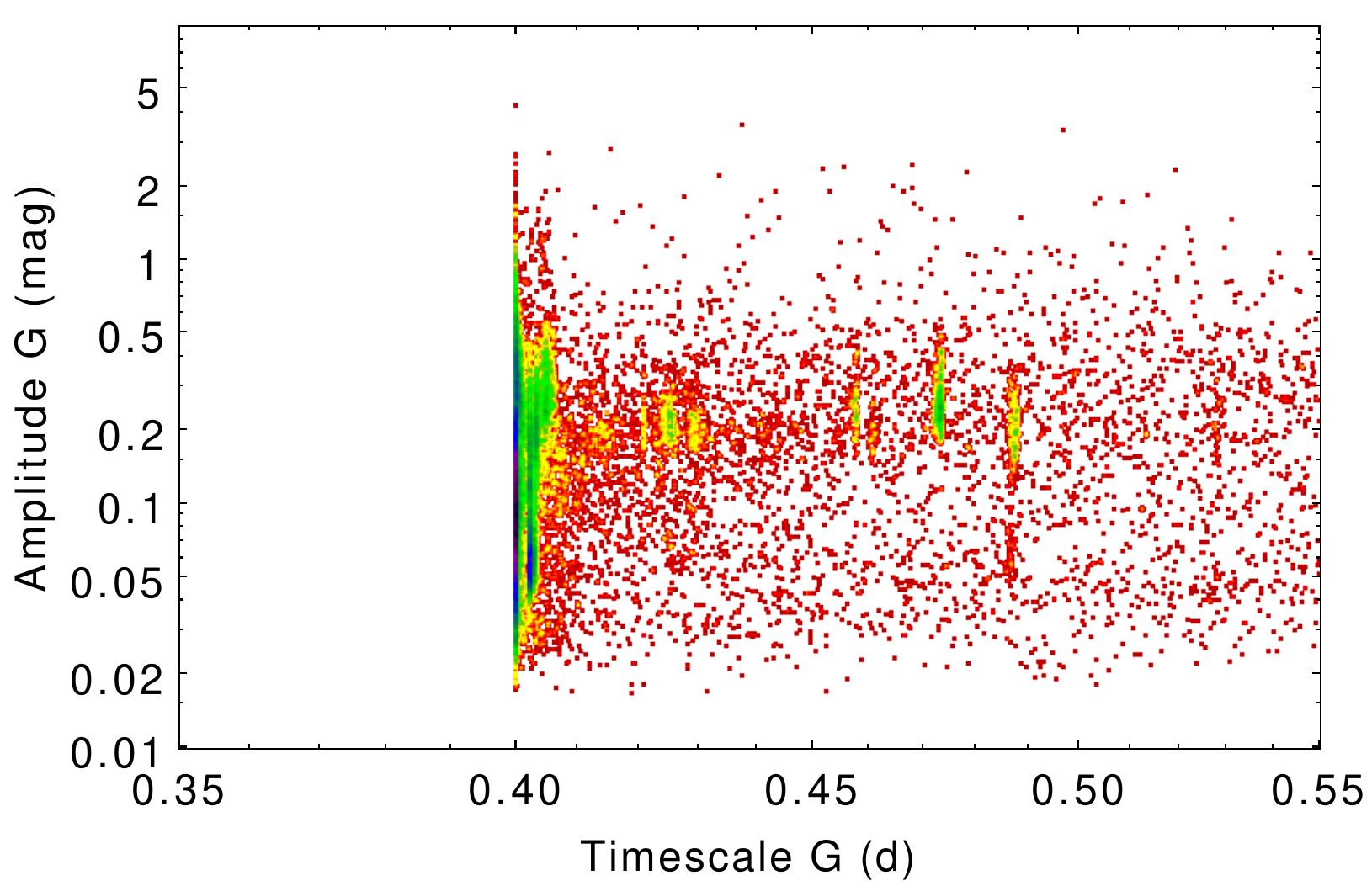}
    \includegraphics[width=\columnwidth]{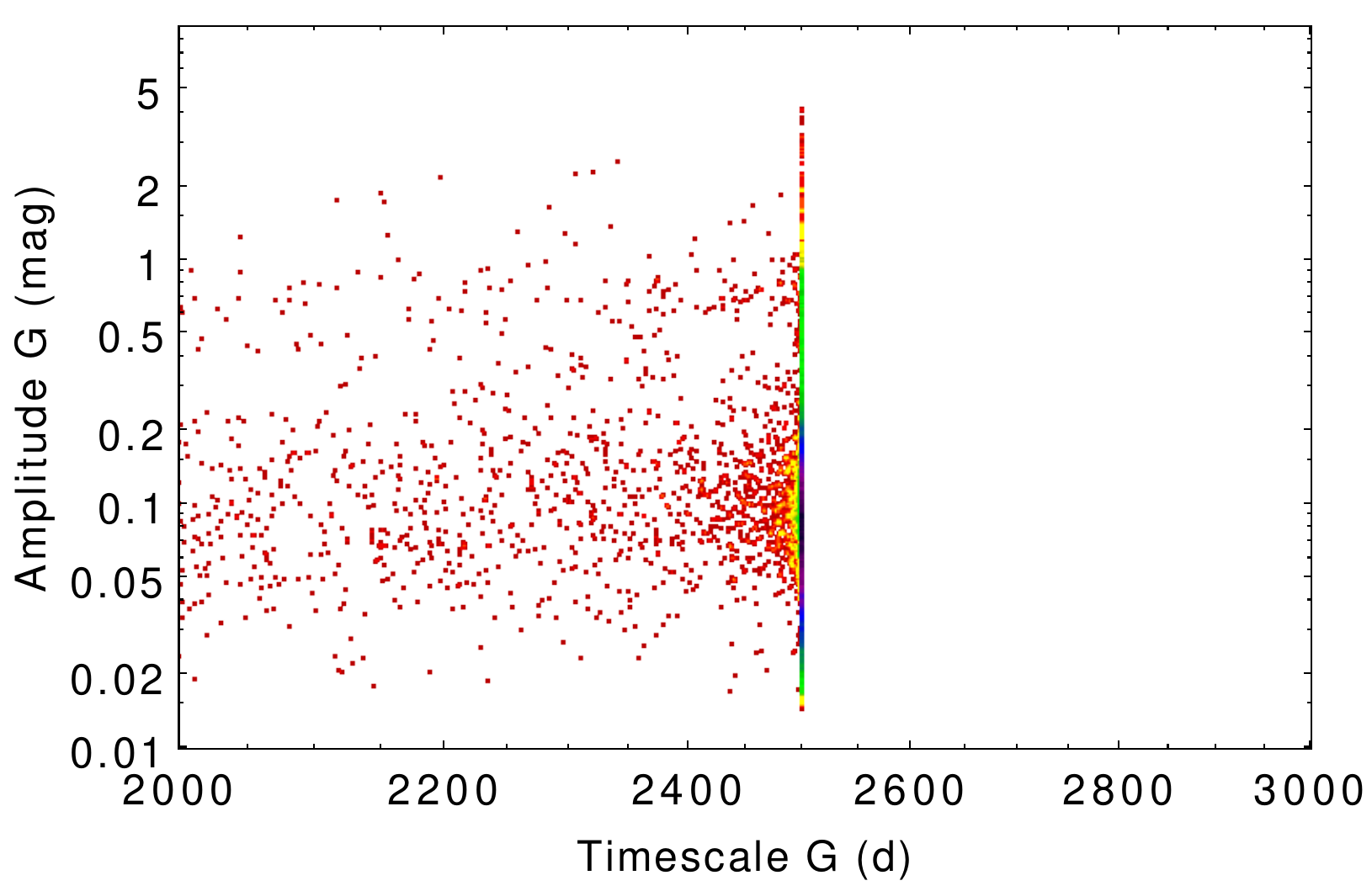}
    \caption{Amplitude vs timescale for the SF method, zoomed near the edges of the allowed range ($0.4-2500$~d), using a density log scale.}
    \label{fig:timescale_ampl_zoom}
\end{figure}

Figure~\ref{fig:timescaleGLS} shows the distribution of GLS timescales before and after the ecliptic-latitude-dependent frequency cuts, as suggested by \citet{Holl2023} and described in Sect.~\ref{ssec:quality_filters}. The pre-cut distribution (red) is shown for reference but is not available in the archive, while the post-cut distribution (green) corresponds to the published \texttt{vari\_yso} table. The main peaks due to spurious signals near $\tau \approx 50, 100, 200$\,d are effectively removed, while some residual peaks remain where suitable ecliptic latitude conditions could not be identified to isolate them.

Figure~\ref{fig:timescale_ampl_zoom} shows the amplitude vs timescale distribution for the SF method near the edges of the allowed timescale range (see Sect.~\ref{sec:varichar}), where artifacts in the derived timescales are present. Users should not rely on SF timescales at these boundaries, while the amplitude values remain reliable as they are measured directly from the data as the peak-to-peak range.

Figure \ref{fig:q_reliability} shows the relation between the $Q$ index and the reliability parameter $R$. See Sect.~\ref{ssec:q_reliability} for details.

\begin{figure}[!htb]
    \centering
    \includegraphics[width=\columnwidth]{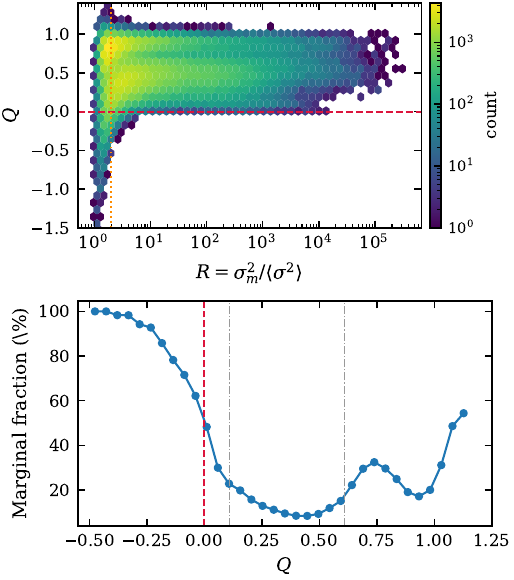}
    \caption{Relation between the periodicity index and the reliability parameter. Top: $Q$ against $R$ on a logarithmic density scale, with the dashed line at $Q=0$ and the dotted line at $R=2$. Bottom: fraction of sources with $R<2$ as a function of $Q$, with the dashed line at $Q=0$ and dash-dotted lines at the $Q=0.11$ and $Q=0.61$ class boundaries.}
    \label{fig:q_reliability}
\end{figure}

\section{Cross-matches}

Table~\ref{table:simbad} provides the main types found for the cross-match between the DR4 YSOs and SIMBAD.

\begin{table}
\caption{Main types for the cross-matched YSOs.}              
\label{table:simbad}      
\centering                                      
\begin{tabular}{l r}          
\hline\hline                        
Main type & Frequency \\
\hline
\texttt{Star} & 17264\\
\texttt{YSO\_Candidate} & 16620\\
\texttt{YSO} & 6051\\
\texttt{OrionV*} & 5743\\
\texttt{EmLine*} & 4714\\
\texttt{TTauri*} & 3629\\
\texttt{Low-Mass*} & 1790\\
\texttt{RSCVnV*} & 1765\\
\texttt{BYDraV*} & 703\\
\texttt{EclBin} & 559\\
\texttt{Variable*} & 396\\
\texttt{LongPeriodV*\_Candidate} & 330\\
\texttt{LongPeriodV*} & 253\\
\multicolumn{2}{c}{$\vdots$}\\
\texttt{Eruptive*} & 42\\
\multicolumn{2}{c}{$\vdots$}\\
\texttt{TTauri*\_Candidate} & 17\\
\hline                                             
Total & 60,637\\
\end{tabular}
 \tablefoot{The table was cut below a frequency of 100 sources, though we kept 2 YSO-related main types.}
 \end{table}

Figures~\ref{fig:ap_ext_sky} and \ref{fig:ap_ext} show the sky distribution of the \gmag extinction for the DR4 YSO sources and the histograms of the extinction and colour excess for the DR4 YSOs as provided in \texttt{gaia\_source} (218,020 sources). See \citet{DR4-DPACP-237}. Figure~\ref{fig:irbrightness} shows the distribution of the DR4 YSOs in \gmag together with their counterpart distributions in different infrared surveys. Table~\ref{tab:ir_magnitude_statistics} provides a statistical summary of these distributions.

\begin{figure*}[!h]
    \centering
    \includegraphics[width=.85\textwidth]{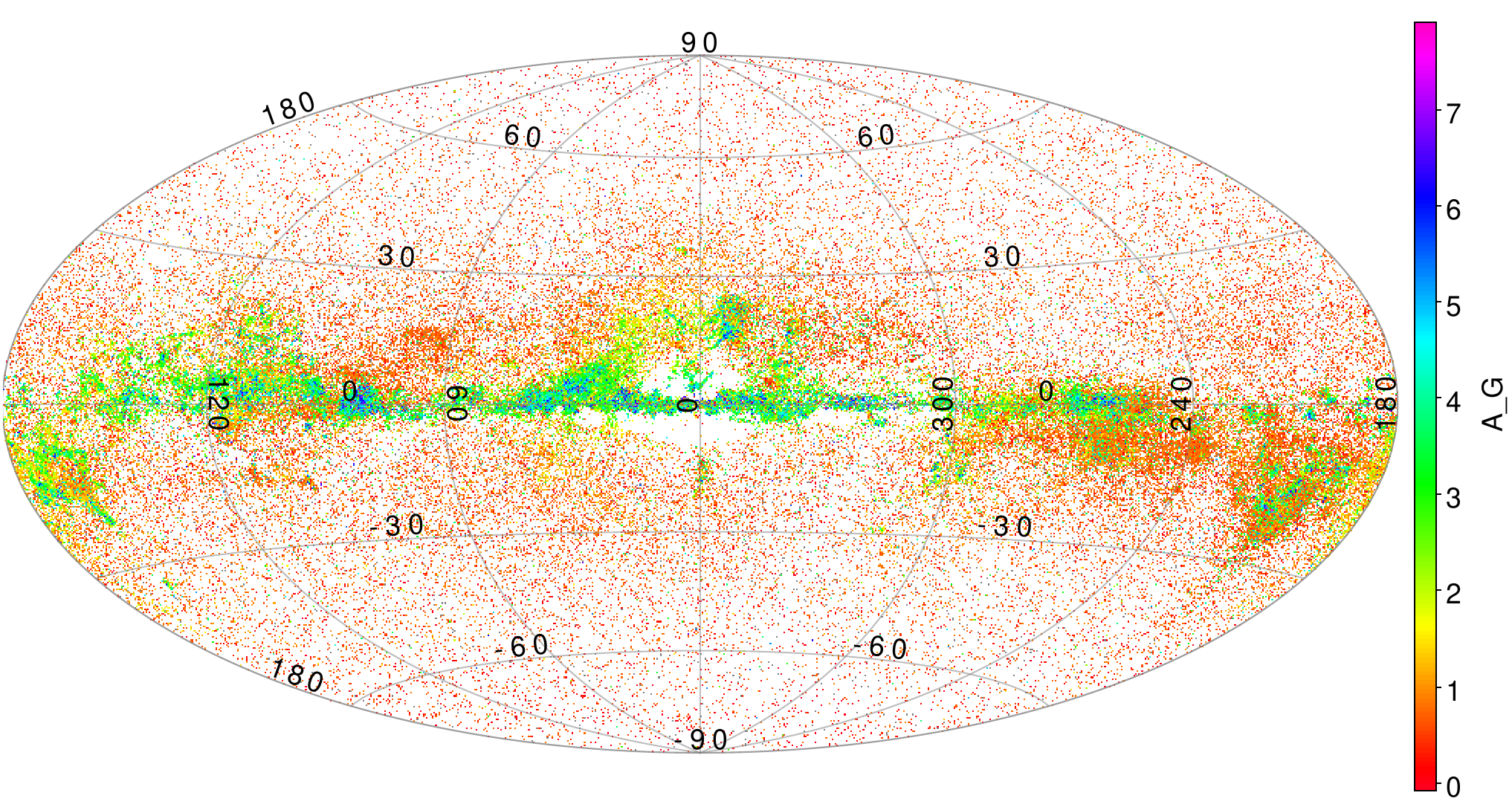}
   \caption{Galactic Aitoff sky distribution of the \gmag extinction for the SOS YSO sources. 
   }
    \label{fig:ap_ext_sky}
\end{figure*}

\begin{figure}[!h]
     \includegraphics[width=\columnwidth]{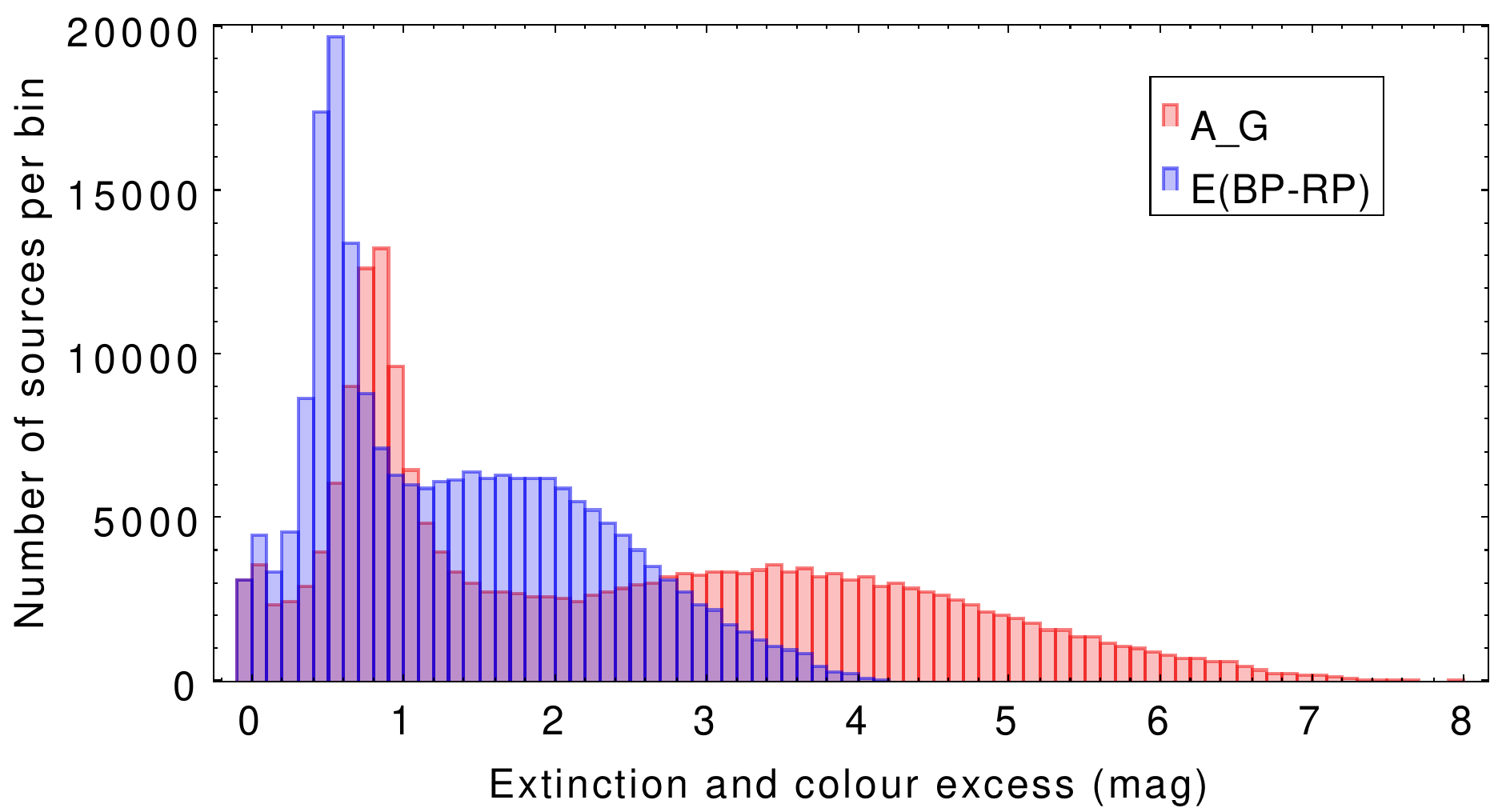}
    \centering
    \caption{\gmag extinction (red) and colour excess E(\gbp-\grp) histograms available for the SOS YSO sources.}
    \label{fig:ap_ext}
\end{figure}

 \begin{table}[!h]
  \centering
  \caption{Apparent-magnitude statistics for the \textit{Gaia}, 2MASS, and unWISE bands.}
  \label{tab:ir_magnitude_statistics}
  \begin{tabular}{lrrr}
  \hline\hline
  Band & $N$ & Median [mag] & st. dev. [mag] \\
  \hline
  \textit{Gaia} $G$      & 218,341 & 17.78 & 1.50 \\
  2MASS $J$     & 209,437 & 14.34 & 1.24 \\
  2MASS $H$     & 209,437 & 13.55 & 1.29 \\
  2MASS $K_s$   & 209,437 & 13.22 & 1.32 \\
  unWISE $W1$   & 202,052 & 13.00 & 1.38 \\
  unWISE $W2$   & 199,248 & 12.87 & 1.41 \\
  \hline
  \end{tabular}
  \tablefoot{The standard deviations describe the source distributions, not individual photometric uncertainties.}
  \end{table}

\begin{figure}
    \centering
    \includegraphics[width=\columnwidth]{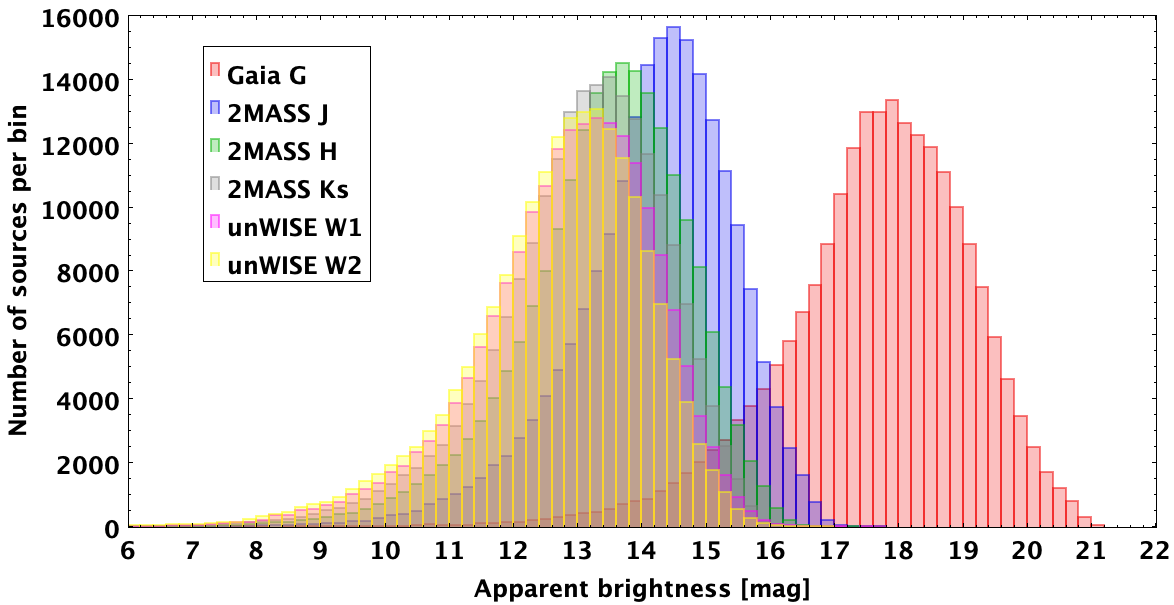}
    \caption{Apparent-magnitude distributions of the \textit{Gaia}-selected sample in the optical \textit{Gaia} $G$ band and the infrared 2MASS and unWISE bands. The distributions are shown for \textit{Gaia} $G$, 2MASS $J$, $H$, and $K_s$, and unWISE $W1$ and $W2$; the ordinate gives the number of sources per magnitude bin. 
    }
    \label{fig:irbrightness}
\end{figure}

\begin{figure}
  \centering
  \includegraphics[width=\columnwidth]{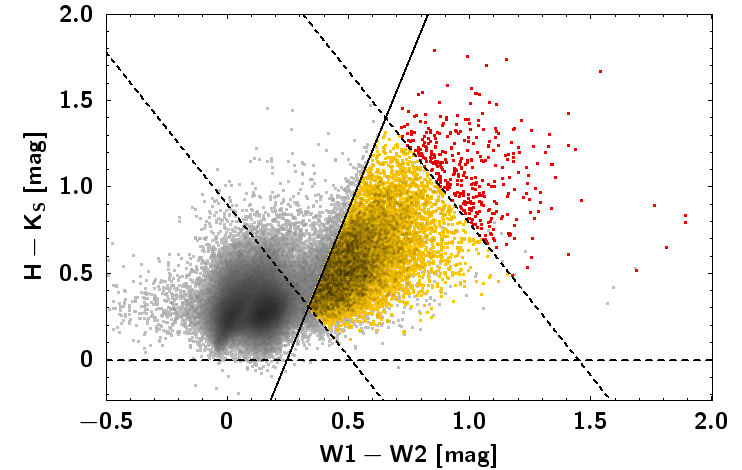} \\
  \includegraphics[width=\columnwidth]{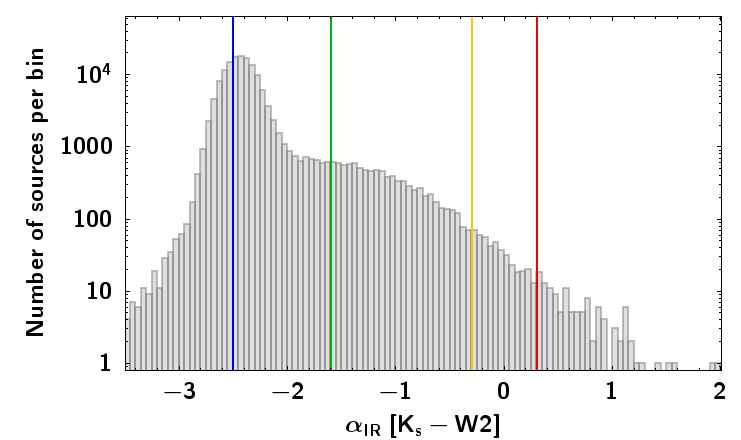}
  \caption{Near- and mid-infrared diagnostics for the \textit{Gaia} DR4 variable-YSO candidates. Upper panel: Observed $H-K_s$ versus $W1-W2$ for the 79\,291 quality-selected sources with $W1\leq13$ mag. Grey dots show source density; orange and red points occupy the Class~II and Class~I colour regions, respectively (see Sect.\ref{sect:evolstatus}).
  The black lines show the corresponding colour boundaries. These regions do not reproduce the full Koenig--Leisawitz classification because $W3$ data are unavailable. Lower panel: Distribution of the observed three-band spectral index $\alpha_{\rm IR}$ fitted over $K_s$, $W1$, and $W2$ for the 147\,436-source quality-selected sample. Lines mark the conventional $\alpha_{\rm IR}=-2.5$ (blue), $-1.6$ (green), $-0.3$ (orange), and $+0.3$ (red) boundaries \citep{Greene1994,Evans2009} for Class III no disk, Class III thin disk, Class II, Flat, and Class 0/I boundaries.
  }
  \label{fig:ir_appendix_d4}
\end{figure}

\end{appendix}
\end{document}